\documentclass[11pt]{article}
\usepackage[T1]{fontenc}
\usepackage{lmodern}
\usepackage{fullpage}
\usepackage{amsmath,amsthm,amssymb,xcolor,mathtools,bm}
\usepackage{enumitem}
\setlist[itemize,enumerate]{itemsep=2pt,parsep=0pt,topsep=4pt}
\setlist[description]{labelindent=2em,itemsep=2pt,parsep=0pt,topsep=4pt,font=\normalfont\itshape}
\usepackage{tikz}
\usetikzlibrary{arrows.meta,positioning,fit,backgrounds,shapes.multipart}
\usepackage{subcaption}
\usepackage{thmtools,thm-restate}
\usepackage{hyperref}
\usepackage{cleveref}

\usepackage{complexity}

\declaretheorem{theorem}
\declaretheorem[sibling=theorem]{lemma}
\declaretheorem[sibling=theorem]{corollary}

\declaretheorem[sibling=theorem]{conjecture}
\declaretheorem[sibling=theorem]{claim}
\declaretheorem[numbered=no,name=Claim]{claim*}
\declaretheorem[numbered=no,name=Main Question]{mainquestion}
\declaretheorem[sibling=theorem]{definition}

\newcommand{\fo}{\mathsf{FO}}
\newcommand{\fok}{\fo^{k}}
\newcommand{\fot}{\fo_{\mathtt{UQ}}}
\newcommand{\fokt}{\fok_{\mathtt{UQ}}}
\newcommand{\fop}{\fo_{\mathtt{LQ}}}
\newcommand{\fokp}{\fok_{\mathtt{LQ}}}

\newcommand{\efok}{\exists\fok}
\newcommand{\efop}{\exists\fop}
\newcommand{\efot}{\exists\fot}
\newcommand{\efokt}{\exists\fokt}
\newcommand{\efokp}{\exists\fokp}
\newcommand{\uq}{uniform-quantified}
\newcommand{\fv}[1]{\mathsf{FV}(#1)}
\newcommand{\irr}{irreducible}

\renewcommand{\models}{\vDash}

\newcommand{\elq}{existential linear-quantified}

\newcommand{\eps}{\varepsilon}
\newcommand{\child}[1]{\mathrm{children}(#1)}
\newcommand{\ldcseth}{\textsf{LD-C-SETH}}
\newcommand{\pwseth}{\textsf{pw-SETH}}
\newcommand{\twseth}{\textsf{tw-SETH}}
\newcommand{\mc}[1]{\mathsf{MC}(#1)}
\newcommand{\clausetarget}[2][pw]{\hypertarget{#1-clause:#2}{#2}}
\newcommand{\clauseref}[2][pw]{\hyperlink{#1-clause:#2}{\textnormal{#2}}}
\newcommand{\seth}{\textsf{SETH}}
\newcommand{\kov}{\textsf{$k$-OV}}
\newcommand{\ksum}{\textsf{$k$-SUM}}

\newcommand{\ppk}{\mathsf{PP}^k}
\newcommand{\sovc}{\textsf{SOVC}}

\newcommand{\sat}{\textsc{SAT}}
\newcommand{\parent}[1]{\mathrm{parent}(#1)}
\newcommand{\adv}{\Diamond}

\newcommand{\node}[1]{\mathsf{v}_{#1}}
\newcommand{\tup}[1]{\mathsf{tuple}(#1)}
\newcommand{\satis}[1]{\mathsf{sat}_j(#1)}
\newcommand{\dom}[1]{\mathsf{dom}(#1)}
\newcommand{\omp}[1]{\omega_{{#1}}}
\newcommand{\gmp}{\mathsf{MP}}
\newcommand{\satab}{satisfaction table}
\newcommand{\epk}{\mathsf{EP}^k}
\newcommand{\hphi}{\hat{\varphi}}

\title{The fine-grained complexity of bounded-variable first-order queries revisited}
\author{
  Michael Lampis \qquad Yiren Lu\\[4pt]
  \small LAMSADE, CNRS UMR7243, Universit\'e Paris Dauphine-PSL, 75775 Paris, France\\
  \small\nolinkurl{michail.lampis@dauphine.fr},
\nolinkurl{yiren.lu@dauphine.psl.eu} }
\date{}

\begin{document}

\maketitle

\begin{abstract}
  We revisit the fine-grained complexity of evaluating Boolean queries with a
  bounded number of variables over sparse structures. In a recent work [PODS
  2027] Nakamura and Uezato asked for fragments of FO$^k$ where the trivial
  $O(n^k|\phi|)$ algorithm can be improved to $f(|\phi|)m^{k-\varepsilon}$.
  Their findings indicate that such improvements are impossible (unless $k\le
  3$), even if we restrict ourselves to primitive positive (PP$^k$) formulas,
  subject to the Max-3-SAT hypothesis.  We provide two counterpoints to these
  findings.

  First, we take into account the recent falsification of the Max-3-SAT
  hypothesis. Leveraging new algorithms for finding hypercliques we show that,
  not only is the hypothesis used by Nakamura and Uezato false, but in fact
  their conclusion is false as well. Specifically,  we obtain for each $k\ge3$
  an algorithm with running time $2^{O(|\phi|)}m^{k-\varepsilon}$ for all of
  FO$^k$. For PP$^k$ we improve this to also have a linear dependence on
  $|\phi|$.

  Second, we argue that Nakamura and Uezato's approach of considering fragments
  that contain PP$^k$ neglects interesting families where even larger algorithmic
  improvements are possible.  To this end we consider $\fokt$, a fragment
  obtained via a natural syntactic restriction on the order of re-quantification.
  We observe that $\fokt$ formulas are general enough to capture many important
  applications, but can be model-checked in time $O(m^{k-1}|\phi|)$. More
  importantly, we use this fragment to make a tight connection with fine-grained
  parameterized complexity: we show that the existential fragment of $\fok$ (or
  $\fokt$) can be model-checked in time $m^{k-1-\varepsilon}|\phi|^{O(1)}$ if and
  only if the Treewidth-SETH is false.
\end{abstract}

\section{Introduction}

First-order logic model checking ($\mc{\fo}$, for short) is a fundamental
problem in database theory and finite model theory. While $\mc{\fo}$ is
$\PSPACE$-complete in general~\cite{vardi_complexity_1982}, for the fragment
$\fok$ where the number of variables $k$ is bounded, a formula $\phi\in \fok$
can be model-checked using a natural dynamic programming algorithm in time
$O(n^k|\phi|)$~\cite{vardi_complexity_1995}, where $n$ is the domain size
of the input structure. Can this be improved? A recent work by Nakamura and
Uezato~\cite{nakamura_fine-grained_2026} answers this question in a negative
way. It is conditionally established that the $n^k$ bound cannot be
improved even for the so-called $\ppk$ fragment, where only existential
quantifiers and conjunctions are allowed. They therefore focused on the sparse
setting, motivated by many examples of fragments of $\fok$ established to have
$m^{k-\eps}$ model-checking algorithms~\cite{atserias_size_2013,
gaoCompletenessFirstorderProperties2019}, where $m$ is the size of the
input structure. Their main question is posed as follows:

\begin{mainquestion}
  Which fragments of $\fok$ can be evaluated in $f(|\phi|) \cdot m^{k-\eps}$
  time for some $\eps > 0$ and some computable function $f$?
\end{mainquestion}

They show that, under the \textsf{Sparse Max-3-SAT Hypothesis}, no such fragment
containing $\ppk$ exists for $k\ge 4$. Even in the restricted $k\le 3$ regime,
where they identify several cases where the $m^k$ dependence can be improved,
this comes at the cost of making the dependence on the formula size exponential.
The results appear to give a negative answer to the main question presented
above.

However, the conjecture their result relies on has been refuted in a recent
breakthrough~\cite{alman_finding_2026}. What is more,
the impossibility of $n^{k-\eps}$ algorithms in the dense setting is based on
the \textsf{Hyperclique Conjecture}, which is now also known to be
false~\cite{chan_3-uniform_2026,fischer_hyperclique_2026,alman_finding_2026}. It
is then important to re-establish the impossibility result based on more
credible conjectures, or achieve an algorithmic improvement breaking the
barrier. In this work, we confirm it is the latter case.

\subsection{Our contributions}

In this paper, we study the model-checking
problem for $\fok$ formulas, where $k$ is a small constant. We assume that the given
structure contains a constant number of relation symbols of arity at most some
fixed $r\ge 2$, though all our lower bounds work already for structures with
only one relation of arity $2$ (and all other relations being unary); while our
algorithms generally apply to relations of arity at most $k-1$.
Our first result is a speedup for $\fok$ model checking in general.

\begin{theorem}\label{thm:fok-fast}
  For every $k\ge 3$, over any structure with maximum relation arity $r\le k-1$,
  there exists $\eps_k>0$ such that there is an algorithm solving $\mc{\fok}$ in
  $n^{k-\eps_k}2^{O(|{\phi}|)}$ time.
\end{theorem}

It is worth noting that this result applies even to the dense
setting\footnote{Of course, in this case the restriction to relations of arity
  at most $k-1$ is crucial, as otherwise reading the input may take time
  $\Omega(n^k)$. In the sparse setting, we can handle arbitrary arity
relations and achieve $m^{k-\eps}$. See~\cref{sec:sparse-k-ary} for details.}.
Moreover, for the $\ppk$ fragment we obtain the same result but with a linear
dependence on the formula length. Recall that Nakamura and
Uezato~\cite{nakamura_fine-grained_2026} established conditional impossibility
results for $\ppk$ model checking in time $n^{k-\eps}$ (Corollary 32) and
$m^{k-\eps}$ (Theorem 8) for any $\eps>0$ even if we allow arbitrary dependence
on the formula length. Therefore, we obtain a refutation of the conclusions
of~\cite[Theorem 8, Corollary 32]{nakamura_fine-grained_2026}. Since the number
of variables is bounded by the number of quantifiers, this also gives an
$O_k(n^{k-\eps_k})$ algorithm for $k$-quantifier $\fo$ model checking for
relations of arity at most $k-1$.
The key ingredient is an application of the improved algorithm for the
generalized matrix product problem that was recently discovered~\cite[Theorem
3]{alman_finding_2026}, combined with an optimized transition of the natural
dynamic programming table for the $O(n^k)$ algorithm.

Even though our results show that $n^k$ is \emph{not} the correct answer for the
complexity of $\fok$ model checking, there are two main reasons one could find
the result above unsatisfying. First, the dependence on the formula size is
exponential, which is particularly problematic, as re-quantification allows us
to consider long formulas. Second, the improvement $\eps$ we obtain on the
exponent is, at the moment, minuscule, and tends to $0$ as $k$ tends to infinity
and it seems this can only be improved if further breakthroughs for generalized
matrix product appear. These two considerations motivate the following main question:

\begin{mainquestion}
  Which fragments of $\fok$ can be evaluated in $m^{k-\varepsilon}|\phi|^{O(1)}$
  time for some \emph{substantial} (non-vanishing) $\eps > 0$?
\end{mainquestion}

We note that asking for such an improvement for all of $\fok$ would likely be
too ambitious, because~\cite[Theorem 39]{nakamura_fine-grained_2026} already
showed that such an algorithm, for any $\eps>0$, would falsify the \kov{}
hypothesis. Indeed, our first step is to place this result on more solid ground,
reproving the same complexity lower bound for the same fragment, but under the
\textsf{Linear-Depth-Circuit-SETH} (\ldcseth{})~\cite{lampis_circuits_2026},
which is implied by (and therefore more credible than) the \kov{}
hypothesis.

\begin{theorem}\label{thm:fok-hard-long-formula}
  For any $k\ge 3,\eps>0$, $\mc{\efok}$ cannot be solved in
  $m^{k-\eps}|\phi|^{O(1)}$ time even for negation-free, equality-free
  formulas over a single binary relation, unless $\ldcseth{}$ fails.
\end{theorem}

The conclusion of the above discussion is that if we aim for an algorithm with
polynomial dependence on $|\phi|$, while achieving a non-vanishing improvement
on the exponent of $m^k$, we should restrict ourselves to an appropriate
fragment of $\fok$. Intuitively, our goal would be to replicate the $O(m^{k-1})$
model-checking algorithm for $\fo_k$, the $k$-quantifier $\fo$ fragment, by Gao,
Impagliazzo, Kolokolova and
Williams~\cite{gaoCompletenessFirstorderProperties2019}, but for a more general
case. We will do this by proposing a syntactic restriction on the order in which
variables can be re-quantified which will allow us to combine the ideas of the
algorithm of~\cite{gaoCompletenessFirstorderProperties2019} with dynamic
programming.

To explain our restriction, recall that $\fo_k$ formulas can be assumed without
loss of generality to be in \emph{prenex normal form} (PNF), so in the syntax
tree of $\fo_k$, quantifiers form a path starting from the root and each
quantifier has a unique successor. We generalize the idea in the following
sense: we consider $\fok$ formulas where, although each quantifier can have
multiple successors, all successors must bind the same variable. Concretely, we
create a tree by contracting each (quantifier-free) path connecting two
quantifier nodes into an edge; then every quantifier node in this tree must bind
the same variable as all its \textit{siblings}.
\Cref{fig:uq-example} shows an $\fot^3$ formula and its contracted quantifier
tree: in the contracted tree, the two children of $\forall y$ ($\exists z$ and
$\forall z$) both bind $z$, and the two children of $\forall z$ ($\exists x$ and
$\forall x$) both bind $x$.
\begin{figure}[t]
  \centering
  \captionsetup[subfigure]{aboveskip=6pt}
  \tikzset{
    quant/.style={inner sep=1.8pt, font=\small, text=blue!65!black},
    conn/.style={inner sep=1.8pt, font=\small, text=black!85},
    atom/.style={inner sep=1.8pt, font=\footnotesize, text=teal!60!black},
    spine/.style={-{Stealth[length=4pt,width=2.8pt]}, semithick, black!75},
    leaf/.style={-{Stealth[length=4pt,width=2.8pt]}, black!55}
  }
  \begin{subfigure}[b]{0.56\textwidth}
    \centering
    \begin{tikzpicture}[x=1.18cm, y=1.30cm]
      \node[quant] (q1)  at (0, 0)       {$\exists x$};
      \node[quant] (q2)  at (0.64, 0)    {$\forall y$};
      \node[conn]  (c1)  at (1.22, 0)    {$\land$};

      \node[conn]  (c2)  at (1.80, 0.44) {$\lor$};
      \node[quant] (qz1) at (2.46, 0.66) {$\exists z$};
      \node[atom]  (a1)  at (3.38, 0.66) {$E(x,z)$};
      \node[atom]  (a3)  at (2.68, 0.22) {$E(x,y)$};

      \node[quant] (qz2) at (1.80,-0.42) {$\forall z$};
      \node[conn]  (c4)  at (2.40,-0.42) {$\land$};
      \node[quant] (qx1) at (3.04,-0.18) {$\exists x$};
      \node[quant] (qx2) at (3.04,-0.66) {$\forall x$};
      \node[atom]  (a4)  at (3.98,-0.18) {$E(x,z)$};
      \node[atom]  (a5)  at (3.98,-0.66) {$E(x,y)$};

      \draw[spine] (q1)  -- (q2);
      \draw[spine] (q2)  -- (c1);
      \draw[spine] (c1)  -- (c2);
      \draw[spine] (c2)  -- (qz1);
      \draw[spine] (c1)  -- (qz2);
      \draw[spine] (qz2) -- (c4);
      \draw[spine] (c4)  -- (qx1);
      \draw[spine] (c4)  -- (qx2);

      \draw[leaf]  (c2)  -- (a3);
      \draw[leaf]  (qz1) -- (a1);
      \draw[leaf]  (qx1) -- (a4);
      \draw[leaf]  (qx2) -- (a5);

      \node[font=\normalsize, text=black!45] at (4.72, 0) {$\Rightarrow$};

      \begin{scope}[shift={(5.15, 0)}]
        \node[quant] (rq1)  at (0, 0)       {$\exists x$};
        \node[quant] (rq2)  at (0.62, 0)    {$\forall y$};
        \node[quant] (rqz1) at (1.28, 0.42) {$\exists z$};
        \node[quant] (rqz2) at (1.28,-0.42) {$\forall z$};
        \node[quant] (rqx1) at (1.94,-0.18) {$\exists x$};
        \node[quant] (rqx2) at (1.94,-0.66) {$\forall x$};

        \draw[spine] (rq1)  -- (rq2);
        \draw[spine] (rq2)  -- (rqz1);
        \draw[spine] (rq2)  -- (rqz2);
        \draw[spine] (rqz2) -- (rqx1);
        \draw[spine] (rqz2) -- (rqx2);
      \end{scope}
      \path (0, 0.88) (0, -0.82);
    \end{tikzpicture}
    \caption{$\fot^3$ syntax tree and contracted quantifier tree.}\label{fig:uq-example}
  \end{subfigure}%
  \hfill
  \begin{subfigure}[b]{0.42\textwidth}
    \centering
    \begin{tikzpicture}[x=1.22cm, y=1.30cm]
      \node[quant] (bq1)  at (0, 0)        {$\exists x$};
      \node[quant] (bq2)  at (0.62, 0)     {$\exists y$};
      \node[conn]  (bc1)  at (1.18, 0)     {$\land$};
      \node[atom]  (ba1)  at (1.18, -0.50) {$E(x,y)$};
      \node[conn]  (bc2)  at (1.78, 0)     {$\lor$};

      \node[quant] (bqz)  at (2.40, 0.50)  {$\exists z$};
      \node[conn]  (bc3)  at (2.96, 0.50)  {$\land$};
      \node[quant] (bqw2) at (3.58, 0.68)  {$\exists w$};
      \node[atom]  (ba4)  at (4.50, 0.68)  {$E(z,w)$};
      \node[atom]  (ba2)  at (3.80, 0.24)  {$E(z,y)$};

      \node[quant] (bqw)  at (2.46, -0.42) {$\exists w$};
      \node[atom]  (ba3)  at (3.40, -0.42) {$E(w,x)$};

      \draw[spine] (bq1)  -- (bq2);
      \draw[spine] (bq2)  -- (bc1);
      \draw[spine] (bc1)  -- (bc2);
      \draw[spine, orange!75!black] (bc2) -- (bqz);
      \draw[spine] (bqz)  -- (bc3);
      \draw[spine] (bc3)  -- (bqw2);
      \draw[spine, violet!70!black] (bc2) -- (bqw);

      \draw[leaf]  (bc1)  -- (ba1);
      \draw[leaf]  (bc3)  -- (ba2);
      \draw[leaf]  (bqw2) -- (ba4);
      \draw[leaf]  (bqw)  -- (ba3);

      \begin{pgfonlayer}{background}
        \draw[rounded corners=5pt, fill=orange!9, fill opacity=0.85,
        draw=orange!75!black, densely dashed]
        (-0.36, 0.23) -- (1.58, 0.23) -- (2.26, 0.88) -- (5.04, 0.88)
        -- (5.04, 0.08) -- (2.28, 0.08) -- (1.92, -0.20)
        -- (1.72, -0.20) -- (1.72, -0.76) -- (0.58, -0.76)
        -- (0.58, -0.24) -- (-0.36, -0.24) -- cycle;
        \draw[rounded corners=4.5pt, fill=violet!8, fill opacity=0.80,
        draw=violet!65!black, densely dashed]
        (-0.30, 0.17) -- (1.92, 0.17) -- (2.46, -0.18) -- (4.38, -0.18)
        -- (4.38, -0.69) -- (0.64, -0.69) -- (0.64, -0.18)
        -- (-0.30, -0.18) -- cycle;
      \end{pgfonlayer}
      \node[font=\footnotesize, text=orange!75!black, inner sep=1pt] at (4.74, 0.24) {$\phi_1$};
      \node[font=\footnotesize, text=violet!70!black, inner sep=1pt] at (4.12, -0.42) {$\phi_2$};
      \path (0, 0.88) (0, -0.82);
    \end{tikzpicture}
    \caption{$\efop$ formula $\phi$ with paths $\phi_1,\phi_2$.}\label{fig:lq-example}
  \end{subfigure}
  \caption{Illustrative syntax trees for our two fragments $\fot$ and $\efop$.}\label{fig:fragments-examples}
\end{figure}
The details of the definition of $\fokt$ are deferred to~\cref{def:fot}. As we
will discuss, $\fokt$ is a natural fragment that is rich enough to capture many
interesting properties; for instance, distance-$d$ connectivity, which
is a famous property inexpressible in $\fo_k$ for fixed $k$ and large
$d$ and expressible in $\fo^3$, is in fact also expressible in $\fot^3$. We
give some further examples of properties expressible in $\fokt$
in~\cref{sec:uq-examples}. Furthermore, a classical result of Immerman, Buss,
and Barrington~\cite[Corollary 3.2]{immerman_number_2001} shows that the
properties describable by a uniform sequence of $\fo$ sentences using at most
$k+1$ distinct variables are exactly those checkable in $\DSPACE[n^k]$. We
remark that the sentences constructed in their proof are already \uq{}, so
uniform sequences of $(k+1)$-variable $\fot$ sentences also capture exactly
$\DSPACE[n^k]$.
We also remark $\fo_k\subset \fokt$ (by definition), and $\fo^{k-1}\subset
\fokt$ (proved in~\cref{lem:uq-inclusion-left}). These arguments justify $\fokt$
as a natural and powerful fragment of $\fok$. Most importantly for our purposes,
we show that $\fokt$ is in fact a good answer to our main question.

\begin{theorem}\label{thm:fokt-mc}
  For every $k\ge 3$, there is an algorithm solving $\mc{\fokt}$ in time
  $O_k(n^{k-2}m|\phi|)$.
\end{theorem}

We give some intuition about the algorithm.
We will use bottom-up dynamic programming over the syntax tree, and for each
quantifier node $v$ compute a \emph{\satab{}} with up to $n^{k-1}$ entries that
records which assignments to variables other than $x_i$ in
$\phi_v=Q_v x_i.\,\varphi_v$ make
$\phi_v$ hold. Then at a quantifier labeled $Q_v x_i$ whose successor quantifier
nodes all bind $x_j$, after enumerating the assignments to all other $k-2$
variables, for each successor quantifier node the table reduces to a unary
predicate on $x_i$, and $\varphi_v$ now reduces to an $\fo^2$ formula over
$x_j,x_i$.
Then our goal is to determine for each assignment to $x_j$ whether every (resp.
any) assignment to $x_i$ satisfies the formula if $Q_v=\forall$ (resp.
$\exists$), and this takes $O(m)$ time using the algorithm
in~\cite{gaoCompletenessFirstorderProperties2019}. It is worth noting that our algorithm has
linear dependence on the
formula length, which is the best one can hope for.

The natural next question is whether $\fokt$ can be model-checked even faster,
but there is already a good reason to believe that our algorithm is optimal.
Indeed, $\fokt$ generalizes $\fo_k$ and Gao et al. already established that
model checking $\fo_k$ for some $k\ge 3$ in time $m^{k-1-\varepsilon}$ is
equivalent to disproving the so-called \textsf{Sparse OV Conjecture} (\sovc{}),
which is implied by \kov{}. One thing we could try to do then is provide better
evidence for the optimality of our algorithm, as we did
with~\cref{thm:fok-hard-long-formula}. We achieve this, but in a much stronger
sense: we are able to find a natural fine-grained complexity hypothesis which is
\emph{exactly equivalent} to the optimality of our algorithm for $\efokt$, the
existential fragment of $\fokt$. The hypothesis we use is the \textsf{Primal
Treewidth SETH} (\twseth{})~\cite{lampisKSUMHardnessImplies2026}, which states
that the natural dynamic programming for \textsc{SAT} parameterized by treewidth
is optimal. Treewidth is an extremely well-studied notion which is widely used
in parameterized complexity to obtain DP-based \FPT{} algorithms and
\twseth{} is equivalent to the hypothesis that such algorithms for the most
fundamental problems (\textsc{Independent Set}, $q$-\textsc{Coloring},
\textsc{Max Cut}) are optimal. It is known that \twseth{} is implied by numerous
other well-known hypotheses, including \kov{}, \ldcseth{}, but also a version of
\ksum{} which remains plausible despite recent algorithmic
advances~\cite{lampisKSUMHardnessImplies2026}. Hence, our results imply that
improving our algorithm would have consequences significantly more far-reaching
than a falsification of \sovc{}. Furthermore, because we establish an
\emph{equivalence}, \twseth{} is exactly the correct hypothesis for our problem,
meaning that a possible falsification of the hypothesis would immediately also
give a faster algorithm for $\efokt$ (and indeed for all of $\efok$) for
sufficiently large $k$. In this sense, our results are similar in spirit to Gao
et al. who also established an equivalence between \sovc{} and the complexity of
$\mc{\fo_k}$. Our statement is as follows:

\begin{restatable}{theorem}{foktEquiv}\label{thm:fokt-mc-hard-equivalence}
  The following statements are equivalent:
  \begin{enumerate}
    \item\label{twseth-item0} \twseth{} is false.
    \item\label{twseth-item1} There exist $\eps>0,k\ge 3$ such that
      $\mc{\efokt}$ can be solved in $m^{k-1-\eps}|\phi|^{O(1)}$ time.
    \item\label{twseth-item2} There exist $\eps>0,k\ge 3$ such that $\mc{\efok}$
      can be solved in $m^{k-1-\eps}|\phi|^{O(1)}$ time.
    \item\label{twseth-item3} There exist $\delta>0,k_0>2$ such that $\forall
      k\ge k_0$ $\mc{\efok}$ can be solved in $m^{(1-\delta)k}|\phi|^{O(1)}$ time.
  \end{enumerate}
\end{restatable}

We make two remarks regarding this theorem. First, the hardness of breaking the
$k-1$ barrier for $\efokt$ is equivalent to that for $\efok$. This suggests that
although $\efokt$ is a weaker fragment in terms of expressive power, it can
actually be seen as a complexity-theoretic hard core, at least for existential
formulas. This is further evidence that $\fokt$ is a natural fragment. Second,
(\ref{twseth-item3}) is actually much stronger than (\ref{twseth-item2}): it
asserts a \textit{proportional} saving for all sufficiently large fixed $k$,
whereas the latter only asserts an \textit{additive} saving for some fixed $k$.
And as a matter of fact, (\ref{twseth-item3}) implies an $m^{k-1-\eps}$
algorithm with arbitrary $\eps$ for large enough $k$. This suggests the
existence of a strong barrier at exponent $k-1$, further improving the
credibility of \twseth{} itself.

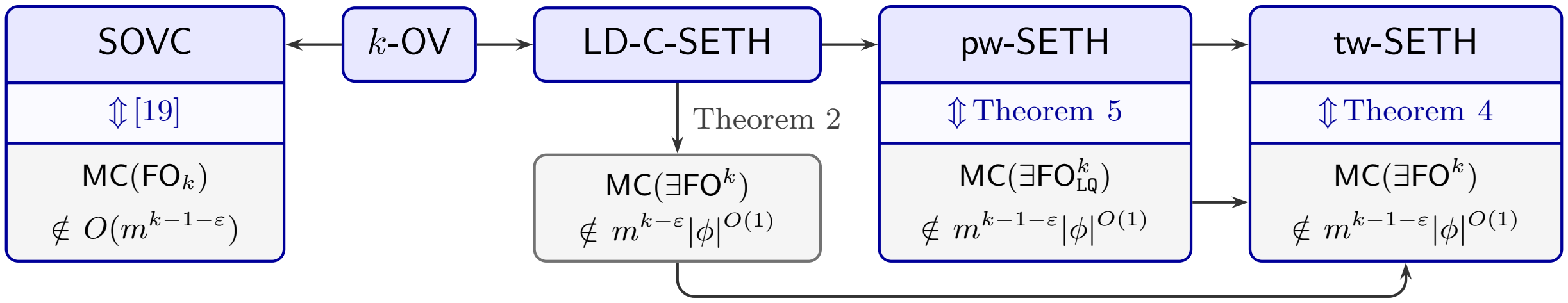
\begin{figure}[t]
  \centering
  \begin{tikzpicture}[
      hyp/.style={rectangle, rounded corners=3.5pt, draw=blue!60!black,
        fill=blue!9, thick, inner xsep=5pt, inner ysep=4pt,
      align=center, font=\normalsize},
      logic/.style={rectangle, rounded corners=3.5pt, draw=black!55,
        fill=black!4, thick, inner xsep=5pt, inner ysep=4pt,
      align=center, font=\footnotesize},
      eqcard/.style={rectangle split, rectangle split parts=3,
        rectangle split part fill={blue!9, blue!2, black!4},
        rectangle split draw splits=true,
        rounded corners=3.5pt, draw=blue!60!black, thick,
      text width=#1, align=center, inner xsep=4.5pt, inner ysep=4pt},
      imp/.style={-{Stealth[length=5pt,width=3.4pt]}, thick, black!80},
      lbl/.style={font=\footnotesize, text=black!75, inner sep=2pt}
    ]
    \node[eqcard=2.55cm] (c1) {%
      {\normalsize\strut\sovc{}}%
      \nodepart{two}%
      {\footnotesize\color{blue!60!black}$\Updownarrow$\,\cite{gaoCompletenessFirstorderProperties2019}}%
      \nodepart{three}%
      {\footnotesize$\mc{\fo_k}\vphantom{\efokp}$\\[2pt]$\notin O(m^{k-1-\eps})\vphantom{|\phi|^{O(1)}}$}%
    };

    \node[hyp, inner xsep=7pt, right=0.58cm of c1.one east, anchor=west] (h0) {\strut\kov{}};

    \node[hyp, text width=2.60cm, right=0.58cm of h0.east, anchor=west] (h2) {\strut\ldcseth{}};

    \node[eqcard=2.90cm, right=0.58cm of h2.east, anchor=one west] (c3) {%
      {\normalsize\strut\pwseth{}}%
      \nodepart{two}%
      {\footnotesize\color{blue!60!black}$\Updownarrow$\,\Cref{thm:fokp-mc-hard-equivalence}}%
      \nodepart{three}%
      {\footnotesize$\mc{\efokp}$\\[2pt]$\notin m^{k-1-\eps}|\phi|^{O(1)}$}%
    };

    \node[eqcard=2.90cm, right=0.58cm of c3.one east, anchor=one west] (c4) {%
      {\normalsize\strut\twseth{}}%
      \nodepart{two}%
      {\footnotesize\color{blue!60!black}$\Updownarrow$\,\Cref{thm:fokt-mc-hard-equivalence}}%
      \nodepart{three}%
      {\footnotesize$\mc{\efok}\vphantom{\efokp}$\\[2pt]$\notin m^{k-1-\eps}|\phi|^{O(1)}$}%
    };

    \node[logic, text width=2.60cm, anchor=south] (l2) at (h2 |- c3.south) {%
      $\mc{\efok}\vphantom{\efokp}$\\[2pt]$\notin m^{k-\eps}|\phi|^{O(1)}$%
    };

    \draw[imp] (h0.west) -- (c1.one east);
    \draw[imp] (h0.east) -- (h2.west);
    \draw[imp] (h2.east) -- (c3.one west);
    \draw[imp] (c3.one east) -- (c4.one west);

    \draw[imp] (h2.south) -- node[lbl, right=2pt] {\Cref{thm:fok-hard-long-formula}} (l2.north);

    \draw[imp] (c3.three east) -- (c4.three west);
    \draw[imp, rounded corners=5pt] (l2.south) -- ([yshift=-0.35cm]l2.south |- c3.south) -| (c4.south);
  \end{tikzpicture}
  \caption{A hierarchy of hardness results for $\mc{\fo}$ in bounded-quantifier
  or bounded-variable scenarios.}\label{fig:hardness-hierarchy}
\end{figure}

Finally, since our investigation has up to this point led us to make a
connection with treewidth, it is natural to turn our attention to a more
path-like variant. Recall that $\fot$ generalizes the idea of each quantifier
having a unique successor, roughly by making it possible to consider all
successors in a batch efficiently. An alternative way of generalizing this is
ensuring that whenever $G\models\phi$, there exists a single root-to-leaf path
(along with some quantifier-free parts attached to it) certifying it. For
example, consider the formula $\phi$ in~\cref{fig:lq-example}: because the
satisfaction of a disjunction node only requires the satisfaction of one of its
children, $G\models \phi$ if and only if $G\models \phi_1$ or $G\models \phi_2$,
corresponding to the two highlighted certifying \emph{paths}. Capturing this, we
define the \emph{\elq{}} fragment $\efop$, where every conjunction node must
have at least one of its two operands be quantifier-free. We remark that $\efop$
is syntactically incomparable with $\efot$, and as we will show
in~\cref{thm:lq-fast},
$\mc{\efokp}$ can also be solved in $O_k(n^{k-2}m|\phi|)$ time. The most interesting aspect of $\efokp$ is that improving this
algorithm is equivalent to refuting the \textsf{Primal Pathwidth SETH}
(\pwseth{}), the pathwidth analogue of \twseth{}. This further strengthens the
connection between fine-grained complexity and $\fok$ model checking.
\begin{restatable}{theorem}{fokpEquiv}\label{thm:fokp-mc-hard-equivalence}
  The following statements are equivalent:
  \begin{enumerate}
    \item\label{pwseth-item1} \pwseth{} is false.
    \item\label{pwseth-item2} There exist $\eps>0,k\ge 3$ such that
      $\mc{\efokp}$ can be solved in $m^{k-1-\eps}|\phi|^{O(1)}$ time.
    \item\label{pwseth-item3} There exist $\delta>0,k_0>2$ such that $\forall
      k\ge k_0$ $\mc{\efokp}$ can be solved in $m^{(1-\delta)k}|\phi|^{O(1)}$ time.
  \end{enumerate}
\end{restatable}
Similar to the argument above, the contrast between (\ref{pwseth-item2}) and
(\ref{pwseth-item3}) provides strong evidence for the credibility of \pwseth{}.
With these results, for the problem of first-order model checking under bounded
quantifiers or bounded variables, we can establish a hierarchy of hardness
(equivalence) results as summarized in~\cref{fig:hardness-hierarchy}.

\subsection{Background and related work}\label{sec:related-work}

\paragraph{Fine-grained hypotheses.} With recent advances in algorithmic techniques,
many long-standing and widely-used hardness assumptions in the literature have
been
refuted~\cite{openai_exponential_2026,claude_time_2026,chan_3-uniform_2026,fischer_hyperclique_2026,alman_finding_2026}.
This challenges the hardness foundation of the optimality of many algorithms,
and the community has to seek algorithmic improvements or rebuild hardness
results based on more credible assumptions.
A more robust approach is to pinpoint the exact hardness of a problem via
two-way reductions, establishing that an algorithm can be improved if and only
if a corresponding complexity hypothesis fails.
The $\mc{\fo_k}\not\in O(m^{k-1-\eps})$ equivalence to \sovc{} established by
Gao et al. is a perfect example, as it takes the \textit{exact amount} of
hardness rather than just relying on \seth{} and therefore stands for now
despite the refutation of
\seth{}~\cite{openai_exponential_2026,claude_time_2026}.
In a similar spirit, a line of recent
work~\cite{lampisPrimalPathwidthSETH2025,lampis_circuits_2026,lampisKSUMHardnessImplies2026}
aims to build the hardness results based on a hierarchy of complexity
hypotheses, including those mentioned in this work, which can all be implied by
\kov{}.
In~\cref{sec:fgc-hypotheses}, we mention the definitions and connections of
several relevant hypotheses.

\paragraph{Bounded-quantifier formulas.}
The standard brute-force algorithm for $\mc{\fo_k}$ runs in $O(n^k)$ time. This
trivial algorithm was improved by Ryan Williams in
2014~\cite{williams_faster_2014}, who presented an algorithm that works for
binary structures in time $O(n^{k-3+\omega})$ where $\omega$ is the matrix
multiplication exponent, and asked whether one can beat the trivial algorithm
for higher-arity structures. The new breakthroughs on $k$-hyperclique directly
lead to an affirmative answer to this question, as implied also
by~\cref{thm:fok-fast}.
Recall that Gao et al.~\cite{gaoCompletenessFirstorderProperties2019}
established a hardness equivalence class for $\mc{\fo_k}$ in $m^{k-1-\eps}$
time, and this motivated Bringmann, Fischer and
Künnemann~\cite{bringmann_fine-grained_2019} to conduct a finer analysis for the
$\exists^k\forall$-quantified $\fo$ properties over graphs, and establish a nice
hardness hierarchy using a hardness parameter they developed. Some members in
the hierarchy are equivalent to the hyperclique conjectures, so the recent
refutation yields improved algorithms for those cases.

\paragraph{Space complexity.} Bounded-variable first-order logic is closely linked to
space complexity: uniform families of constant-variable sentences capture
$\PSPACE$~\cite{immerman_upper_1982}, with $(k+1)$-variable families capturing
$\DSPACE[n^k]$~\cite{immerman_number_2001}; adding fixpoint operators makes even
2-variable queries $\PSPACE$-complete~\cite{dziembowski_bounded-variable_1996},
while bounding quantifier alternation rank yields completeness for the
\emph{tree hierarchy}~\cite{chen_parameterized_2019}, a hierarchy of complexity
classes defined via certain space-bounded alternating machines.

\paragraph{Restricted classes of graph structures.}
Starting from Courcelle's theorem~\cite{courcelleMonadicSecondorderLogic1990},
there has been a lot of work studying the complexity of model checking on a
restricted class $\mathcal{C}$ of graphs, developing model-checking
algorithms running in $\FPT$ time $f(|\phi|)|G|^{O(1)}$ for $G\in\mathcal{C}$.
The class $\mathcal{C}$ ranges across bounded
treewidth~\cite{courcelleMonadicSecondorderLogic1990},
nowhere-dense~\cite{groheDecidingFirstOrderProperties2017}, bounded
twin-width~\cite{bonnetTwinwidthTractableFO2022}, and most recently, monadically
dependent~\cite{dreier_first-order_2026}, the most general hereditary class to
admit $\FPT$ model checking under
$\FPT\ne\AW[*]$~\cite{dreier_flip-breakability_2024}.

\section{Preliminaries}\label{sec:prelim}

\subsection{Notation and terminology}\label{sec:notation}

For an integer $n \ge 1$, we write $[n] = \{1, \dots, n\}$. All logarithms
$\log$ are base~$2$. We use $O_{k}(\cdot)$ to suppress multiplicative factors
depending only on $k$ and the fixed vocabulary.

\paragraph{Relational structures.}
A \emph{vocabulary} $\tau$ is a finite set of relation symbols, each associated
with a positive integer arity. A $\tau$-\emph{structure} $G$ consists of a
finite non-empty \emph{domain} $\dom{G}$ and, for each $r$-ary relation symbol
$R \in \tau$, a relation $R^G \subseteq \dom{G}^{r}$. We write $n_G = |\dom{G}|$
and $m_G = |\dom{G}| + \sum_{R \in \tau} |R^G|$ for the domain size and the
\emph{size} of $G$, respectively, omitting the subscript when $G$ is clear from
context. We stress again that unless stated otherwise, we assume that
\textbf{the vocabulary has constant size and all relations have arity bounded by
$r$}.

\paragraph{First-order logic.}
For a fixed $k \ge 1$, the \emph{$k$-variable fragment} $\fok$ consists of all
$\fo$ formulas whose variables belong to $X = \{x_1, \dots, x_k\}$. For $i \in
[k]$, we write $X_{\overline{i}} = X \setminus \{x_i\}$. Define
$X_{\overline{i,j}}$ analogously.
Given a $\tau$-structure $G$, a formula $\phi$, and an assignment $\alpha$
covering the set $\fv{\phi}$ of free variables of $\phi$, we write $G, \alpha
\models \phi$ if $\phi$ holds in $G$ under $\alpha$, or $\alpha \models \phi$
when $G$ is clear from context.
In this paper, without loss of generality, we assume that \textbf{all the input
$\fo$ sentences start with a quantifier}, as if one does not, we can handle the
outermost quantified subformulas independently and combine their results in
linear time.

\paragraph{Syntax trees and normal forms.}
An $\fo$ formula is in \emph{negation normal form} (NNF) if $\neg$ appears only
directly in front of atoms, and we treat each atom, together with the preceding
$\neg$ if it exists, as a single \emph{literal}. Every $\fo$ formula can be
converted into an equivalent NNF formula of linear size in linear time by
pushing negations downward~\cite{gajarsky_fo_2015}, so we will assume without
loss of generality that \textbf{formulas are given in NNF}.
We let $\phi_v$ denote the subformula rooted at $v$ where $v$ is a node of the
syntax tree.
When $v$ is a quantifier node labeled $Q_v x_i$, we write $\phi_v = Q_v x_i.\,
\varphi_v$. We assume conjunctions and disjunctions are binary.

\paragraph{Dynamic programming framework.}
The model-checking algorithms in this paper are based on a bottom-up dynamic
programming framework over the syntax tree.
For each quantifier node $v$ labeled $Q_v x_i$, we define its \emph{\satab{}}
$\lambda_v : \dom{G}^{X_{\overline{i}}} \to \{0,1\}$ as follows: for each
$\alpha \in \dom{G}^{X_{\overline{i}}}$, $\lambda_v(\alpha) = 1$ if and only if
$\alpha \models \phi_v$.
For the quantified subformula $Q_v x_i.\,\varphi_v$, we define the \emph{localized
formula} $\hphi_v$ of $\varphi_v$ to be the quantifier-free formula obtained
from $\varphi_v$ by replacing each outermost quantified subformula $Q_u x_j.\,
\varphi_u$ in $\varphi_v$ with a $(k-1)$-ary predicate $\lambda_u$ over
$X_{\overline{j}}$ interpreted via the table $\lambda_u$.
At the root $\mathrm{rt}$ of $\phi$, $\lambda_{\mathrm{rt}}$ is constant
everywhere, so returning any entry of $\lambda_{\mathrm{rt}}$ decides whether $G
\models \phi$ in $O(1)$ time. Therefore, if we can compute $\lambda_v$ for every
quantifier $v$, we can decide $G \models \phi$ using the same amount of time.

\subsection{Fine-grained complexity hypotheses}\label{sec:fgc-hypotheses}

\begin{conjecture}[\kov{}~\cite{williams_fine-grained_2018}]
  For every $\eps > 0$, there is no (randomized) algorithm that takes as input $k$
  sets $A_1,\ldots,A_k \subseteq \{0,1\}^d$ of $n$ Boolean vectors each and
  decides whether there exist $a_1 \in A_1,\ldots,a_k \in A_k$ that are orthogonal
  (i.e., $\sum_{j=1}^{d}\prod_{i=1}^{k} a_i[j] = 0$) in time $n^{k-\eps}d^{O(1)}$.
\end{conjecture}
\kov{} is a family of conjectures defined for every $k\ge 2$, generalizing the
original definition of \textsf{$2$-OV} by~\cite{williams_new_2005}. Moreover, by
definition, $(k+1)$\textsf{-OV} implies $k$\textsf{-OV} for every $k\ge 2$.
When we say some consequence is implied by \kov{} without specifying a
particular value of $k$, we mean \kov{} for every fixed $k\ge 2$. For example,
the failure of \ldcseth{} as described below implies there exists some $k_0$
where $k_0$\textsf{-OV} fails, and therefore we say \ldcseth{} is implied by
\kov{}.

\begin{conjecture}[{\ldcseth{}~\cite{lampis_circuits_2026}}]
  For every $\delta > 0$, there is no algorithm that takes as input a bounded
  fan-in Boolean circuit of size $s$ with $n$ inputs and depth at most $\delta n$
  and decides whether it is satisfiable in time $(2-\delta)^{n}s^{O(1)}$.
\end{conjecture}
Other than \kov{}, \ldcseth{} is closely related to and implied by the
\textsf{NC-SETH} defined for circuits of bounded fan-in and polylogarithmic
depth due to Abboud, Hansen, Vassilevska Williams and
Williams~\cite{abboud_simulating_2016}, whose refutation would still produce
highly non-trivial circuit lower bounds that do not seem within near reach even
today.

Recall that the \emph{primal graph} of a CNF formula $\psi$ has the variables of
$\psi$ as vertices, with an edge between two variables whenever they appear
together in some clause. \pwseth{} is implied by \ldcseth{} defined above, and
independently also by a weakened version of the \textsf{Set Cover Conjecture}
(\textsf{SCC})~\cite{lampisPrimalPathwidthSETH2025}\footnote{The original
  \textsf{SCC} of Cygan et al.~\cite{cyganProblemsHardCNFSAT2016} asserts that for
  every $\eps > 0$ there is a constant $s$ such that \textsc{Set Cover} on a
  universe of size $n$ with sets of size at most $s$ admits no $(2-\eps)^n$-time
  algorithm; this bounded-size version was recently
  refuted~\cite{chen_refuting_2026,koana_subexponential-time_2026}. By contrast,
  the unrestricted \textsf{SCC} (unbounded set size)---as well as
  \textsf{Log-SeCoCo}~\cite{krauthgamer_set_2019} (set size $O(\eps^{-1}\log n)$)---remains plausible, and unrestricted \textsf{SCC} implies
\pwseth{}.}. \twseth{} is implied by \pwseth{}, and independently also by a
weakened version of the \textsf{$k$-SUM Hypothesis}
(\ksum{})~\cite{lampisKSUMHardnessImplies2026}%
\footnote{\ksum{} is mostly known as conjecturing that the meet-in-the-middle
  algorithm for the $k$-SUM problem is optimal, namely \textit{no $n^{\lceil
  k/2\rceil-\eps}$ algorithm is possible}. For odd $k$, it becomes \textit{no
  $n^{k/2+\frac 12-\eps}$ algorithm is possible}, which has been refuted
  by~\cite{chan_3sum_2026}. The version \twseth{} relies on is \textit{no
  $n^{k/2-\eps}$ algorithm is possible for every $k$} regardless of the parity,
which remains plausible.}.

\begin{conjecture}[{\pwseth{}~\cite{lampisPrimalPathwidthSETH2025}}]
  For every $\eps > 0$, there is no algorithm that takes as input a CNF
  formula\footnote{The conjecture stays equivalent even when the input is
  restricted to 3-CNF~\cite{lampisPrimalPathwidthSETH2025}. The same holds also for \twseth{}~\cite{lampisKSUMHardnessImplies2026}.} $\psi$ together with a
  path decomposition of its primal graph of width $p$ and decides whether $\psi$
  is satisfiable in time $(2-\eps)^{p}|\psi|^{O(1)}$.
\end{conjecture}

\begin{conjecture}[{\twseth{}~\cite{lampisKSUMHardnessImplies2026}}]
  For every $\eps > 0$, there is no algorithm that takes as input a CNF formula
  $\psi$ together with a tree decomposition of its primal graph of width $t$ and
  decides whether $\psi$ is satisfiable in time $(2-\eps)^{t}|\psi|^{O(1)}$.
\end{conjecture}

\section{Improved model-checking algorithm for
\texorpdfstring{$\fok$}{FO\textasciicircum{}k}}\label{sec:fok-fast}

In this section, we employ the recent breakthrough result
from~\cite{alman_finding_2026} to build a model-checking algorithm breaking the
$n^k$-barrier for $\fok$.
We compute for each quantifier node $v$ its \satab{} $\lambda_v$. Consider a
simple case where $k=3$, $v$ is labeled $\exists x_1$ and has a conjunction as
its child that connects two quantifier nodes $u,w$ respectively labeled $\exists
x_2,\exists x_3$. Then we can compute $\lambda_v$ from $\lambda_u$ and
$\lambda_w$:
\[
  \lambda_v(a_2,a_3)=\bigvee_{a_1\in \dom{G}}\lambda_u(a_1,a_3)\wedge\lambda_w(a_1,a_2).
\]
This is a Boolean matrix product, and for larger $k$ it matches the generalized
matrix product. In the paper~\cite{alman_finding_2026} breaking the
\textsf{Hyperclique Hypothesis}, a byproduct is an algorithm for computing
generalized matrix product faster than the trivial algorithm. We now give the
definition and the result below.
\begin{definition}[{Generalized matrix product~\cite{lincoln_tight_2018}}]
  Given $k$ $k$-tensors $A_1,\ldots,A_k$, each of dimensions $n\times\dots\times
  n$, the generalized matrix product $C=\gmp_k(A_1,\ldots,A_k)$ is a $k$-tensor
  given by
  \[
    C(i_1,\ldots,i_k)=\sum_{\ell=1}^n\prod_{j=1}^k
    A_j(i_1,\ldots,i_{j-1},\ell,i_{j+1},\ldots,i_k).
  \]
\end{definition}

A tensor can be seen as a multi-dimensional array. The elements of a
\(k\)-tensor of dimensions $n\times \dots\times n$ ($k$ times) are indexed by
$k$-tuples $\in [n]^k$. Note that a matrix is a $2$-tensor.

\begin{theorem}[{\cite[Theorem 3]{alman_finding_2026}}]
  For every $k \geq 3$, there is an $\eps > 0$ such that $\gmp_k(A_1, \ldots,
  A_k)$ can be computed on $A_1, \ldots, A_k$, each with $n^k$ Boolean entries, in
  $O(n^{k+1-\eps})$ time.
\end{theorem}
Note that $\gmp_2$ denotes the standard matrix product.
For simplicity, we define $\omp{k}$ to be the infimum of $\alpha$ such that
$\gmp_k$ can be computed in $O(n^{\alpha})$. $\omp{k}$ has a trivial lower bound
of $k$ as it takes $n^k$ time to write out the result. And due to the result
above as well as the fact that the matrix multiplication exponent $\omega<3$, we
know for every $k\ge 2$, $k\le \omp{k}<k+1$. For brevity, we use
\(O(n^{\omega_k})\) to denote \(O(n^{\omega_k+\delta})\) for every fixed
\(\delta>0\). As we promised, we will first show how to model-check $\ppk$ in
$O(n^{k-\eps}|\phi|)$ time, and then show how such an algorithm can be adapted
to model-check $\fok$ at the cost of an exponential factor in $|\phi|$.
Before we start, we build the key algorithmic ingredient first.

The main idea is that the truth table corresponding to a conjunction of literals
can be seen as a generalized matrix product by constructing $k$ truth tables
(one for each set of $k-1$ variables) and folding each literal into a table that
contains all the variables of its scope. Note that this is possible because we
restrict ourselves to relations with arity at most $k-1$. Of course, this is the
interesting case, as if the input contains a relation of arity $k$, then reading
the input itself potentially requires at least time $n^k$.

\begin{lemma}\label{lem:fast-extension}
  For a fixed $k\ge 3$, given $t$ literals each over a relation of arity at most
  $k-1$, for any $i\in [k]$, it takes $O(tn^{k-1}+n^{\omp{k-1}})$ to compute a
  table $\rho$ over $\dom{G}^{X_{\overline i}}$ such that for each $\alpha\in
  \dom{G}^{X_{\overline i}}$, $\rho(\alpha)$ is the number of different
  assignments $a$ to $x_i$ such that $\alpha\cup\{x_i\mapsto a\}$ satisfies all
  input literals.
\end{lemma}
\begin{proof}
  Since each relation has arity at most $k-1$, we can build a membership
  table for each relation in $O(n^{k-1})$ time; then we can test the membership of
  each tuple in $O(1)$ time.
  We will create $k$ Boolean tables of size $n^{k-1}$ each, and for $j\in[k]$,
  the table $A_{\overline j}$ is defined over $\dom{G}^{X_{\overline j}}$.
  The tables would altogether encode all the constraints to satisfy the input
  literals.
  We now give the construction. Initially, every $A_{\overline j}$ is set to $1$
  everywhere.
  For each literal over variables $x_{j_1},x_{j_2},\dots,x_{j_{r'}} (r'\le k-1)$,
  we pick an arbitrary index $h\not\in\{j_1,j_2,\dots,j_{r'}\}$, and if $\alpha\in
  \dom{G}^{X_{\overline h}}$ makes the literal false, set $A_{\overline
  h}(\alpha)=0$.
  Then we have for an assignment $\alpha\in \dom{G}^{X_{\overline i}}$,
  \[
    \rho(\alpha)=A_{\overline i}(\alpha)\cdot\left(\sum_{a\in \dom{G}} \prod_{j\neq i}A_{\overline j}(\alpha\setminus\{x_j\mapsto \alpha(x_j)\}\cup\{x_i\mapsto a\})\right).
  \]
  The summation over products takes the form of generalized matrix product, and
  can be computed in $O(n^{\omp{k-1}})$ time. The initialization and
  construction of the $A$ tables takes $O((t+k)n^{k-1})$ time.
\end{proof}

With~\cref{lem:fast-extension}, we are able to establish the following result.

\begin{lemma}\label{lem:ppk-linear-fast}
  For every $k \geq 3$, there is an algorithm that, given a disjunction-free
  $\fok$ NNF formula $\phi$ and structure $G$ with relation arity at most $r\le
  k-1$, determines whether $G\models\phi$ in time $O(n^{\omp{k-1}}|\phi|)$.
\end{lemma}
\begin{proof}
  Suppose we arrive at a quantifier node $v$ labeled $Q_v x_i$ such that we have
  computed $\lambda_u$ for every quantifier node $u$ strictly below $v$, and
  consider $\hphi_v$. Since $\phi$ is disjunction-free, $\hphi_v$ is a conjunction
  of $t$ literals, denoted by $\bigwedge_{j=1}^t L_j$.
  We then apply~\cref{lem:fast-extension} to compute $\rho$ with
  $\{L_j\}_{j\in[t]}$ as input, taking time $O(t n^{k-1}+n^{\omp{k-1}})$.
  Then we set for every $\alpha\in \dom{G}^{X_{\overline i}}$,
  $\lambda_v(\alpha)=1$ if and only if $\rho(\alpha)>0$ when $Q_v=\exists$, or
  $\rho(\alpha)=n$ when $Q_v=\forall$.

  Summing up, we can compute the table $\lambda_v$ for every quantifier node $v$
  in time $O(n^{\omp{k-1}}|\phi|)$.
\end{proof}

Observe that $\ppk$ is disjunction-free, and therefore the algorithm above
applies to $\ppk$ with linear dependence on the formula length, as we promised
in the introduction.
In order to show~\cref{thm:fok-fast}, it remains to handle disjunctions.
The key difference is that we cannot rely on $\hphi_v$ being a conjunction of
literals.
Then for $\exists x_i$, we convert $\hphi_v$ into its disjunctive normal form
$\bigvee_{j=1}^t C_j$ where every $C_j$ is a conjunction of literals, and use
the fact $(\exists x_i.\, \bigvee_{j=1}^t C_j) \Leftrightarrow (\bigvee_{j=1}^t
(\exists x_i.\, C_j))$. We then apply similar computation as
in~\cref{lem:ppk-linear-fast} for every $\exists x_i.\, C_j$. The conversion to
DNF is the step where exponential cost appears.
For $\forall x_i$, the above approach does not apply because $\forall$ cannot be
distributed along disjunctions. However, we can use $(\forall
x_i.\,\hphi_v)\Leftrightarrow(\neg (\exists x_i.\,\neg \hphi_v))$ to reduce the
problem to the $\exists$ case and bitwise negate the resulting table.
Now we give the proof.

\begin{proof}[Proof of~\cref{thm:fok-fast}]
  Assume we arrive at a quantifier node $v$ labeled $Q_v x_i$ such that we have
  computed $\lambda_u$ for every quantifier node $u$ strictly below $v$, and
  consider $\hphi_v$. If $Q_v=\exists$, we convert $\hphi_v$ into a DNF of size at
  most $|\hphi_v|2^{|\hphi_v|}$, taking the form $\bigvee_{j=1}^t C_j$ where each
  $C_j$ is a conjunction of literals and $t\le 2^{|\hphi_v|}$. Then for each
  $C_j$, we apply~\cref{lem:fast-extension} to compute a table $\rho^{(j)}$ over
  $\dom{G}^{X_{\overline i}}$ such that for each $\alpha$, $\rho^{(j)}(\alpha)$
  counts the number of satisfying extensions. Finally for all $\alpha\in
  \dom{G}^{X_{\overline i}}$ we compute $\lambda_v(\alpha)=\bigvee_{j=1}^t
  \lambda_v^{(j)}(\alpha)$ where $\lambda_v^{(j)}(\alpha)=1$ if and only if
  $\rho^{(j)}(\alpha)>0$. If $Q_v=\forall$, we perform the same procedure on the
  NNF of $\neg \hphi_v$ and then bitwise negate the resulting table to get
  $\lambda_v$.

  Since each DNF has at most $2^{|\hphi_v|}$ terms, the time to compute each
  $\lambda_v$ is $O(n^{k-1}|\hphi_v|2^{|\hphi_v|}+n^{\omp{k-1}}2^{|\hphi_v|})$,
  summing up to $n^{\omp{k-1}}2^{O(|\phi|)}$.
\end{proof}

\subsection{On sparse structures over \texorpdfstring{$k$}{k}-ary relations}\label{sec:sparse-k-ary}

\Cref{thm:fok-fast} implies $m^{k-\eps}2^{O(|\phi|)}$ model checking for $\fok$
for structures over relations of arity at most $k-1$. In this subsection, we show
that we can actually handle arbitrary arity relations and still achieve
$m^{k-\eps}2^{O(|\phi|)}$.
Given a structure $G$ and a formula $\phi$, for every atom in the formula
over a relation of arity at least $k$, we can create a new relation of arity at
most $k$ by removing duplicate variables in the atom.
This will introduce $O_k(1)$ new relations, and in $O_k(m)$ time we can compute
the truth set of each relation.
Investigating the proof of~\cref{lem:ppk-linear-fast}, we find the
bottleneck is that~\cref{lem:fast-extension} does not handle $k$-ary relations.
Now we prove a version of~\cref{lem:fast-extension} that can handle sparse input
with $k$-ary relations.
\begin{lemma}\label{lem:fast-extension-sparse}
  For a fixed $k\ge 3$, given $t$ literals each over a relation of arity at most
  $k-1$, and $s$ literals each over a relation of arity $k$, for any $i\in [k]$,
  it takes time $O_k(tn^{k-1}+n^{\omp{k-1}}+(t+s+1)m)$ to compute a table $\rho$
  over $\dom{G}^{X_{\overline i}}$ such that for each $\alpha\in
  \dom{G}^{X_{\overline i}}$, $\rho(\alpha)$ is the number of different
  assignments $a$ to $x_i$ such that $\alpha\cup\{x_i\mapsto a\}$ satisfies all
  input literals.
\end{lemma}
\begin{proof}
  Let $T_1,T_2,\ldots,T_t$ be the $t$ literals over relations of arity at most
  $k-1$, and $S_1,S_2,\ldots,S_s$ be the $s$ literals over relations of arity
  $k$. Let $\varphi_T=\bigwedge_{j=1}^t T_j$ and $\varphi=\varphi_T\land
  \bigwedge_{j=1}^s S_j$. We can scan all the $O_k(m)$ truth tuples of the
  $k$-ary relations, and obtain a set $A$ of all assignments $\alpha\in \dom{G}^X$
  which are in the truth set of at least one such relation, with size
  $|A|=O_k(m)$.

  If every $S_j$ is negative, we then compute a table $\rho$
  using~\cref{lem:fast-extension} over $\dom{G}^{X_{\overline i}}$ with
  $T_1,T_2,\ldots,T_t$ as input, taking time $O(tn^{k-1}+n^{\omp{k-1}})$.
  Then for every $\alpha\in A$, we add $-1$ to $\rho(\alpha|_{X_{\overline i}})$
  if $\neg \varphi(\alpha)\land \varphi_T(\alpha)$, taking time $O_k((t+s+1)m)$.

  Otherwise, we initialize $\rho$ over $\dom{G}^{X_{\overline i}}$ with all
  entries set to $0$.
  Then for every $\alpha\in A$, we add $1$ to $\rho(\alpha|_{X_{\overline i}})$
  if $\varphi(\alpha)$, taking time $O_k((t+s+1)m)$.
\end{proof}

With~\cref{lem:fast-extension-sparse}, we can replace~\cref{lem:fast-extension}
in the proof of~\cref{lem:ppk-linear-fast,thm:fok-fast} and obtain the following
results.
\begin{corollary}
  For every $k \geq 3$, there exists $\eps_k>0$ such that there is an algorithm
  that, given a disjunction-free $\fok$ NNF formula $\phi$ and structure $G$,
  determines whether $G\models\phi$ in time $O_k(m^{k-\eps_k}|\phi|)$.
\end{corollary}
\begin{corollary}
  For every $k\ge 3$, there exists $\eps_k>0$ such that there is an algorithm
  solving $\mc{\fok}$ in time $m^{k-\eps_k}2^{O(|\phi|)}$.
\end{corollary}

\section{A conditional lower bound for long
formulas}\label{sec:fok-long-formula}

The algorithm of the previous section improves the dependence on the domain size
from the trivial $n^k$ to $n^{k-\eps}$. However, if we allow disjunctions in our
formulas, this comes at the substantial cost of making the running time depend
exponentially on the formula size. Since this is clearly undesirable, we would
like to know if the same improvement is possible while keeping the running time
polynomial in the formula size. Nakamura and Uezato~\cite[Theorem
39]{nakamura_fine-grained_2026} already gave significant evidence against such
an improvement by showing that it would imply faster algorithms for \kov{}. We
establish the same lower bound for the same fragment,
but based on the \ldcseth{}. Since falsifying the \ldcseth{} would yield faster
algorithms for \kov{}, our result improves upon that
of~\cite{nakamura_fine-grained_2026} by relying on a more plausible hypothesis.

The proof relies on some standard ideas. For any input circuit, we group the
inputs into $k$ parts, and for each part we use a quantified variable to
represent the assignment to these inputs.
By some normalization argument, the linear-depth circuit can be seen as a
formula $\psi$, i.e., a tree instead of a DAG. Then the formula we model-check
is just the formula $\psi$ with each input replaced by a unary predicate that
\emph{reads out} the corresponding bit from the quantified variable for the
corresponding part.
The constructed structure contains a number of predicates linear in the number
of inputs, and we will use an argument by Nakamura and
Uezato~\cite[Lemma~59]{nakamura_fine-grained_2026} to reduce the number of
predicates to a constant.
Now we establish the following on the hardness of model checking $\mathsf{EP}_k$
when the vocabulary is part of the input.
$\mathsf{EP}_k$ is the negation-free fragment of $\exists\fo_k$.
\begin{lemma}\label{lem:fok-hard-long-formula-pnf}
  For any $k\ge 3$ and $\eps>0$, if there is an algorithm that takes as input a
  finite vocabulary $\tau$ with relations of arity at most $2$, a $\tau$-structure
  $G$ of size $m$ and an $\mathsf{EP}_k$ sentence $\phi$ over $\tau$, and
  determines whether $G\models\phi$ in time $m^{k-\eps}(|\tau|+|\phi|)^{O(1)}$,
  then there exists $\delta > 0$ such that there is an algorithm which takes as
  input a bounded fan-in Boolean circuit of size $s$ with $t$ inputs and depth at
  most $\delta t$ and decides if the circuit is satisfiable in time $(2 -
  \delta)^t s^{O(1)}$.
\end{lemma}
\begin{proof}
  Fix $k\ge 3$, and assume without loss of generality that $0<\eps<1$. By the
  argument in the proof of~\cite[Theorem~38]{lampis_circuits_2026}, to prove the
  lemma it suffices to decide the satisfiability of a \emph{formula} (i.e., a
  fan-in-2 circuit whose non-input gates all have fan-out~1) of size $s$ with $t$
  inputs in time $(2-\delta')^t s^{O(1)}$ for some $\delta'>0$, because any
  bounded fan-in circuit of depth $\delta t$ can be converted into an equivalent
  formula of size $2^{O(\delta t)}$ by duplicating gates, and by choosing
  $\delta>0$ sufficiently small, $(2-\delta')^t\cdot(2^{O(\delta t)})^{O(1)}$ is
  still upper bounded by $(2-\delta)^t$.
  Now suppose we are given such a formula $C$ of size $s$ with $t$ inputs. We
  construct an $\mathsf{EP}_k$ sentence $\phi$ of size $O(k+s)$ and a
  $\tau$-structure $G$ with at most $k2^{\lceil t/k\rceil}$ vertices, where $\tau$
  has no binary relations and $k+2t$ unary predicates, such that $C$ is
  satisfiable if and only if $G\models\phi$. The construction runs in time $O_k(t
  2^{t/k} + s)$.

  Now we explain why the reduction above implies the lemma. Since $G$ has at most
  $k2^{\lceil t/k\rceil}$ vertices and $\tau$ has $k+2t$ unary predicates, its
  size is $m = O(|\dom{G}||\tau|)=O_k(t  2^{t/k})$. Running the assumed
  model-checking algorithm on $(\tau, G, \phi)$ takes time
  \[
    O_k\!\left((t  2^{t/k})^{k-\eps}\big((k+2t)+(k+s)\big)^{O(1)}\right)
    = O_k\!\left(t^{O_k(1)} 2^{(1-\eps/k)t} s^{O(1)}\right).
  \]
  Together with the construction time, the total running time is $O((2-\delta')^t
  s^{O(1)})$ for any $0 < \delta' < 2 - 2^{1-\eps/k}$.

  Now we give the construction. We first partition the $t$ input variables
  $y_1,\dots,y_t$ into $k$ parts $B_1,B_2,\dots,B_k$ of size at most $\lceil
  t/k\rceil$ each. For part $B_i$, there are $2^{|B_i|}$ possible assignments, and
  for the $j$-th assignment we create a vertex $v_{i,j}$ in $G$. We create $k$
  unary predicates $\{A_i\}_{i\in[k]}$, where $A_i$ is true for all $v_{i,\star}$.
  We also create $2t$ unary predicates $\{P_{h,{-}},P_{h,+}\}_{h\in[t]}$, where
  $P_{h,{-}}$ (resp. $P_{h,{+}}$) is true for all the $v_{i,j}$ such that $y_h$
  belongs to $B_i$ and the $j$-th assignment sets $y_h$ to $0$ (resp. $1$).
  Therefore, we have at most $k2^{\lceil t/k\rceil}$ vertices in $G$ and $k+2t$
  unary predicates in $\tau$.
  By quantifying over $k$ variables $x_i$ and forcing $A_i(x_i)$, we obtain a full
  assignment to $t$ variables. Now we can first push all the negations to the
  input variables and then rewrite $C$ as a formula $\varphi_C$ taking inputs
  $x_1,x_2,\dots,x_k$, with every literal of the form $y_h,\neg y_h$ in part $B_j$
  respectively replaced by $P_{h,+}(x_j),P_{h,-}(x_j)$. Then the overall formula
  to check would be
  \[
    \phi=\exists x_1\exists x_2\dots \exists
    x_k.\,\left(\bigwedge_{i=1}^{k}A_i(x_i)\wedge
    \varphi_C(x_1,x_2,\dots,x_k)\right),
  \]
  which is an $\mathsf{EP}_k$ sentence of
  size $|\phi|=O(k+s)$ as claimed. The construction takes
  $O(|\dom{G}||\tau|+s)=O(k2^{\lceil t/k\rceil}(k+2t)+s)=O_k(t2^{t/k}+s)$, and it
  is easy to see $C$ is satisfiable if and only if $G\models \phi$.
\end{proof}

Finally, we use~\cite[Lemma~59]{nakamura_fine-grained_2026} by Nakamura and
Uezato, which reduces model checking over a large vocabulary $\tau$ of unary and
binary relations to a single binary relation (without equality) at the cost of
an $O(\log |\tau|)$ blow-up of the formula and structure.
This implies the following claim ($\epk$ is the negation-free fragment of
$\efok$):
\begin{claim}\label{lem:simulable}
  Fix $k\ge 3$. If $\mc{\epk}$ for equality-free sentences over a single binary
  relation can be solved in $m^{k-\eps}|\phi|^{O(1)}$ time for some $\eps>0$,
  then there is an algorithm that takes as input a finite vocabulary $\tau$ with
  relations of arity at most $2$, a $\tau$-structure $G$ of size $m$ and a
  sentence $\phi$ in $\epk$ and determines whether $G\models\phi$ in time
  $m^{k-\eps}(|\phi|+|\tau|)^{O(1)}$.
\end{claim}

Since $\mathsf{EP}_k\subset \epk\subset \efok$,
combining~\cref{lem:fok-hard-long-formula-pnf} and~\cref{lem:simulable}, we conclude the
proof of~\cref{thm:fok-hard-long-formula}. We remark that the fragment for
which~\cite[Theorem~39]{nakamura_fine-grained_2026} establishes the same lower
bound is also $\epk$, as we mentioned in the introduction. Note that the lower
bound of $m^{k-\eps}(|\phi|+|\tau|)^{O(1)}$ for any $\eps>0$
in~\cref{lem:fok-hard-long-formula-pnf} is for $\mathsf{EP}_k$ and thus $\fo_k$,
which as established by Gao et
al.~\cite{gaoCompletenessFirstorderProperties2019} can be model-checked in time
$O_k(m^{k-1}|\phi|)$ when the vocabulary is fixed.
This contrast comes from the fact that allowing the vocabulary to be part of the
input makes $\fo_k$ \emph{trivially} hard, and in a sense it lifts the $\fo_k$
to $\fok$ because the relations in vocabulary can be simulated by
re-quantification.
This is also why we consider the case of constant vocabulary to be the
interesting one, as shown in~\cref{lem:simulable} handling bounded vocabulary
structures faster implies handling unbounded vocabulary structures faster (and
the reverse implication is trivial)\footnote{We
  remark~\cite[Lemma~59]{nakamura_fine-grained_2026} also gives a similar version
  for $\fok$ so we can also make a similar claim to~\cref{lem:simulable} for
$\fok$.}.

\section{Model checking the \uq{} fragment}\label{sec:uq}

In this section, we study the \uq{} formulas and show that they can be
model-checked in time $m^{k-1}$.
We first give the formal definition of \uq{} below.
\begin{definition}[\uq{}]
  An $\fo$ formula is \uq{} if for every quantified subformula $Qx.\,\phi$, all the
  outermost quantifiers in $\phi$ bind the same variable.
\end{definition}

We show that every \uq{} formula $\phi$ can be model-checked in time
$O_k(n^{k-2}m|\phi|)$. At a quantifier node $Q_v x_i$ whose successor
quantifiers all bind $x_j$, enumerating the other $k-2$ variables reduces the
localized formula $\hphi_v$ to a two-variable formula $\psi(x_j,x_i)$ with unary
predicates over $x_i$ (from the children's \satab{}s) and only $O_k(1)$
input-relation atoms. Branching on all $O_k(1)$ truth combinations of these
atoms collapses the unary predicates in $\psi$ into a single unary predicate
over $x_i$, resulting in a two-variable conjunction that is solvable in $O(m)$
time via Gao et al.~\cite[Lemma~9.1]{gaoCompletenessFirstorderProperties2019}.

\begin{lemma}[{\cite[Lemma 9.1,
  adapted]{gaoCompletenessFirstorderProperties2019}}] \label{thm:fo2-blackbox}
  Given a conjunction of literals $\varphi$ and a structure $G$ of size $m$ such
  that $\fv{\varphi}\subseteq \{x,y\}$, one can compute in time $O(m+|\varphi|)$ a
  \satab{} for $\exists x.\,\varphi$.
\end{lemma}

\begin{lemma}\label{lem:alg-uq-mc}
  For every $k \geq 3$, there is an algorithm that given a \uq{} $\fok$ sentence
  $\phi$ and a structure $G$, determines whether $G\models\phi$ in time
  $O_k(n^{k-2}m|\phi|)$.
\end{lemma}

\begin{proof}
  Suppose we arrive at a node $v$ labeled $Q_v x_i$ defining a subformula
  $\phi_v=Q_v x_i.\,\varphi_v$ such that we have computed $\lambda_u$ for every
  quantifier node $u$ strictly below $v$.
  Without loss of generality, we assume $Q_v=\exists$, as in the proof
  of~\cref{thm:fok-fast} if $Q_v=\forall$, we can first compute a table
  $\lambda_v'$ for $\exists x_i.\,\neg\hphi_v$, and then compute $\lambda_v$ by
  bitwise negating $\lambda_v'$.

  By the definition of \uq{}, we
  can assume every outermost quantifier node $u$ is labeled $Q_u x_j$ for some
  common $j$ (if there is any).
  Suppose $j$ exists and $j\neq i$.
  Recall in the localized formula $\hphi_v$ of $\varphi_v$, each literal is
  (possibly negated) either a relation predicate in the vocabulary of $G$ with
  arity at most $r$, or a $(k-1)$-ary relation predicate $\lambda_u$ for some
  $u$.

  We perform the following for every possible assignment $\alpha$ to variables
  in $X_{\overline{i,j}}$.
  For every atom $R_{\ell}(x_{i_1},\ldots,x_{i_{r_{\ell}}})$ such that $R_\ell$ is
  in the vocabulary of $G$, after substituting the assignment $\alpha$, it becomes
  a predicate which we denote by
  $S_{\ell,{i_1},\ldots,{i_{r_{\ell}}}}(\{x_{i_1},\ldots,x_{i_{r_{\ell}}}\}\cap
  \{x_i,x_j\})$.
  Note that when the intersection is empty, the predicate is just a constant and
  we substitute it with its truth value.
  Let $s$ be the number of non-constant predicates. Since there are a constant
  number of relations in the vocabulary and each has arity at most $r$, $s=O(k^r)$.
  Moreover, by enumerating the truth tuples of $R_{\star}$, we can obtain in
  $O_k(m)$ time the truth tuples of all $S_{\star}$.
  For every relation predicate $\lambda_u$ for some $u$, after substituting the
  assignment $\alpha$ it becomes a unary predicate over $x_i$, which we denote by
  $\Lambda_u$, and the truth table of $\Lambda_u$ can be read out directly from
  $\lambda_u$.
  Overall, $\hphi_v$ simplifies to a formula $\psi$ with two free variables $x_j,
  x_i$, containing $s$ predicates of the form $S_{\star}$ and $O(|\psi|)$
  predicates of the form $\Lambda_{\star}$.

  We consider the following fact: for any literal $L$ in $\psi$, $(\psi\land
  L)\Leftrightarrow (\psi_{\{L\mapsto \top\}}\land L)$, where $\psi_{\{L\mapsto
  \top\}}$ is obtained from $\psi$ by letting $L$ evaluate to $\top$.
  Now we let $\mathcal{C}$ be the set of $2^{s}$ conjunctive Boolean combinations
  of all $s$ predicates $S_{\star}$ in $\psi$. Then according to the discussion
  before the proof,
  \[
    \psi\Leftrightarrow \bigvee_{C\in\mathcal{C}}(\psi\land
    C)\Leftrightarrow \bigvee_{C\in\mathcal{C}}(\psi_{\{C\mapsto \top\}}\land C),
  \]
  where $\psi_{\{C\mapsto \top\}}$ is obtained from $\psi$ by evaluating the atoms
  according to $C$.
  Then $\psi_{\{C\mapsto \top\}}$ consists of only $O(|\psi|)$ literals of the
  form $\Lambda_{\star}$, and we can compute the composition of all such
  predicates in a bottom-up manner
  and obtain a single unary predicate $\Lambda_{C}$ over $x_i$ such that
  $\psi_{\{C\mapsto \top\}}\land C$ is equivalent to $\Lambda_{C}\land C$, a
  conjunction of literals.
  Then apply~\cref{thm:fo2-blackbox} to compute the \satab{} of $\exists x_i.\,
  (\Lambda_{C}\land C)$.
  The disjunction of the resulting tables for every $C\in\mathcal{C}$ gives the
  slice of $\lambda_v$ indexed by $\alpha$.

  If $j=i$ or no such $j$ exists, we arbitrarily pick a $j'\neq i$ and perform the
  same procedure as above. The only difference is that after substituting the
  assignments to $X_{\overline{i,j'}}$, every $\lambda_u$ (if any) reduces to a
  unary predicate over $x_{j'}$ instead of $x_i$, but this does not
  affect~\cref{thm:fo2-blackbox}.

  We now analyze the time complexity. $\mathcal{C}$ has size $2^{s}=O_k(1)$\footnote{Note that the algorithm has a hidden exponential dependence on $k$, and we
    remark that this is also the case for Gao et al.'s algorithm for $\fo_k$, though
    they did not write them explicitly as $k$ is a constant.
  }, and for each $C\in \mathcal{C}$, it takes $O(n|\psi|)$ time to compose all
  the $\Lambda_{\star}$ predicates and $O_k(m+n)$ time to compute the \satab{}
  using~\cref{thm:fo2-blackbox}. The overall time taken by one quantifier node is
  then $O_k(n^{k-2}(n|\psi|+m))=O_k(n^{k-1}|\hphi_v|+n^{k-2}m)$, which sums up to
  $O_k(n^{k-2}m|\phi|)$ since $\sum_{v}|\hphi_v|=O(|\phi|)$.
\end{proof}

We then observe that sometimes formulas which are not \uq{} can be transformed
to obtain this property by a simple manipulation that pushes quantifiers
downwards.
For example, $\exists x_1.\,(\exists x_2.\,E(x_1,x_2) \lor \exists x_3.\,E(x_1,x_3))$
does not satisfy the structural property of \uq{}, but after distributing
$\exists x_1$ along the disjunction, the formula becomes $\exists x_1 \exists
x_2.\,E(x_1,x_2) \lor \exists x_1 \exists x_3.\,E(x_1,x_3)$, satisfying the \uq{}
requirement.
However, when distributing quantifiers in a \uq{} formula, the result will still
be \uq{}. Therefore, we should do the distribution to non-\uq{} formulas
exhaustively to see whether a formula is \emph{essentially} not \uq{}. This
motivates us to give the following definition.
\begin{definition}
  A formula is \irr{} if it has no subformula $\exists x.\,(\phi_1\vee \phi_2)$ or
  $\forall x.\,(\phi_1\wedge \phi_2)$.
\end{definition}
To complete the picture, we show in~\cref{lem:irreducible-nf} that a formula can
be made \irr{} in linear time (proved in~\cref{sec:linear-reduce}). Then we
formally define the \uq{} fragment of $\fo$ formulas, and a complete
characterization of this fragment can be found
in~\cref{sec:uq-characterization}.
\begin{restatable}{lemma}{irreducibleNf}\label{lem:irreducible-nf}
  There is an algorithm that takes an $\fok$ formula $\psi$ as input and outputs
  in $O(k|\psi|)$ time an equivalent \irr{} formula of size at most $O(k|\psi|)$.
\end{restatable}
\begin{definition}[$k$-variable \uq{} fragment]\label{def:fot}
  The fragment $\fokt$ consists of the $\fok$ formulas whose output under the
  normalization algorithm of~\cref{lem:irreducible-nf} can be made \uq{} by adding
  vacuous quantifiers.
\end{definition}

Finally, we can combine~\cref{lem:alg-uq-mc} and~\cref{lem:irreducible-nf} to
establish~\cref{thm:fokt-mc}. Namely, we convert an $\fokt$ formula into an
equivalent \irr{} formula, add vacuous quantifiers to make it \uq{}, and then
apply the algorithm of~\cref{lem:alg-uq-mc}.
We also remark for $k \geq 3$, $\fo^{k-1}\subsetneq \fokt\subsetneq\fok$ where
the right inclusion is immediate, and the left inclusion is shown
in~\cref{lem:uq-inclusion-left} below.
The first separation is witnessed by $k$-clique~\cite{immerman_upper_1982} and
we give examples of the second separation in~\cref{sec:uq-expressibility-limit}.

\begin{lemma}\label{lem:uq-inclusion-left}
  If $\phi\in\fo^{k-1}$, then $\phi\in \fokt$.
\end{lemma}
\begin{proof}
  Let $z$ be a fresh variable not in $\phi$. Given $\phi$, we
  apply~\cref{lem:irreducible-nf} to obtain an equivalent irreducible formula
  $\psi$ of size $O(k|\phi|)$. Then for each quantifier node $v$ in the syntax
  tree of $\psi$, for every outermost quantifier node $u$ strictly below $v$, we
  add a vacuous quantifier $\exists z$ on top of $u$, and then the formula
  becomes \uq{}.
\end{proof}

\section{A logical characterization of \twseth{}}\label{sec:tw-logic}

In this section, we establish~\cref{thm:fokt-mc-hard-equivalence} associating
\twseth{} with breaking the $m^{k-1}|\phi|^{O(1)}$ barrier for $\mc{\efokt}$. We
do this by giving two-way reductions between model checking and satisfiability
of CNF instances. For convenience, we restate the theorem here.

\foktEquiv*

We first present the reduction from satisfiability to model checking that
establishes (\ref{twseth-item1}) $\implies$ (\ref{twseth-item0}).
Perhaps the simplest illustration of the expressive power of re-quantification
is that it allows us to express the existence of a walk of any given length in a
graph using only two variables,
and this is also the main idea of our proof. Consider the following trivial
example: given a nice path decomposition of a CNF formula, we want to select an
assignment for each variable. This can alternatively be viewed as: for each bag,
select an assignment to all the variables in this bag, and the two assignments
for adjacent bags should be consistent on shared variables. Then we create a
structure as follows: for each bag of size $p$, create $2^p$ vertices, each for
one possible assignment to the $p$ variables. Then for two vertices created for
adjacent bags, we add an arc connecting them if their corresponding assignments
are consistent on shared variables. Then a global assignment to all variables
can be extracted from a directed path of size equal to the number of bags, and
this can be recognized using an $\fo^2$ sentence.
For larger $k$, we essentially partition each bag into $k-1$ balanced parts, and
process as above. $k$ variables are enough to recognize $k-1$ directed paths.

In the reverse direction we establish
(\ref{twseth-item0})$\implies$(\ref{twseth-item3}). For each node in the syntax
tree of an input $\efok$ formula, we maintain $k$ groups of Boolean variables of
size $\lceil \log n\rceil$ each to encode the current quantified assignment to
$X$. These variables roughly correspond to a bag in the tree decomposition of
the created CNF. Then we add constraints to make sure at each node, the
corresponding variables encode a valid assignment to $X$, by simulating
re-quantification, conjunction, disjunction, etc.

With the above two reductions, the equivalence
in~\cref{thm:fokt-mc-hard-equivalence} can be established by noticing
(\ref{twseth-item3})$\implies$(\ref{twseth-item2})$\implies$(\ref{twseth-item1}).
Together with $(\ref{twseth-item1})\implies(\ref{twseth-item0})$ and
$(\ref{twseth-item0})\implies(\ref{twseth-item3})$, we have that all four
statements imply each other.

Now we dive into the details of the first reduction.

\begin{lemma}\label{lem:tw-sattofo}
  If there exist $\eps>0, k\ge 3$ such that there exists an algorithm that takes
  as input a structure $G$ and a negation-free $\efokt$ formula $\phi$
  and decides whether $G\models\phi$ in time $m^{k-1-\eps}|\phi|^{O(1)}$, then
  there exists $\eps'>0$ such that given a 3-CNF formula $\psi$ and a tree
  decomposition of the primal graph of $\psi$ of width $p$, the satisfiability of
  $\psi$ can be determined in time $(2-\eps')^{p}|\psi|^{O(1)}$.
\end{lemma}

\begin{proof}
  Suppose we are given a 3-CNF instance $\psi$ with $t$ variables and $O(t^3)$
  clauses, and a tree decomposition of the primal graph of $\psi$ of width $p$. We
  will construct a structure $G$ and an $\efokt$ formula $\phi$ such that
  $G\models\phi$ if and only if $\psi$ is satisfiable, with $|\phi|=O_k(t^3)$ and
  $m=O_k(2^{\frac {p}{k-1}}t^3)$. We use $k+3$ different relations of arity at most
  $2$ and the structure is constructed in $O(m)$ time.

  Before we proceed, let us explain why this construction implies the lemma.
  Suppose there exists $0<\eps<1,k\ge 3$ such that a faster model-checking
  algorithm exists. Given the CNF instance $\psi$, we construct $G,\phi$ in time
  $O(m)$ and run the hypothetical model-checking algorithm in time
  \[
    m^{k-1-\eps}|\phi|^{O(1)} = 2^{\frac{p}{k-1}(k-1-\eps)}t^{O_k(1)} =
    \left(2^{\frac{k-1-\eps}{k-1}}\right)^p t^{O_k(1)},
  \]
  which is $(2-\eps')^p |\psi|^{O_k(1)}$
  for $\eps'<2-2^{\frac{k-1-\eps}{k-1}}$.

  Now we start the construction.
  Given a 3-CNF instance over variables $y_1,\dots,y_t$, and an associated tree
  decomposition of the primal graph of width $p$, by adapting the construction
  in~\cite[Lemma 2.1]{lampisPrimalPathwidthSETH2025} to tree decomposition, we can
  obtain a nice tree decomposition of the primal graph of $\psi$ of width $p$, and
  an injective function $b$ mapping each clause to a bag containing all its
  variables. We then partition the variables into $k-1$ parts
  $\bm{P}=\{P_1,\dots,P_{k-1}\}$ such that $|B_v\cap P_j|\leq \lceil
  \frac{p+1}{k-1}\rceil$ for each bag $B_v$, using a greedy DFS as in~\cite[Lemma
  2.2]{lampisPrimalPathwidthSETH2025}. For simplicity, we denote $B_v\cap P_j$ by
  $B_{v,j}$.

  For every possible assignment $\sigma\in \{0,1\}^{B_{v,j}}$ to $B_{v,j}$, we
  introduce a vertex $a_{v,j,\sigma}$. Then for each bag we introduce at most
  $(k-1)2^{\lceil \frac{p+1}{k-1}\rceil}$ vertices. We also introduce $k-1$
  special vertices $s_1,\dots,s_{k-1}$. Now we define the relations in the
  structure. We create $k+2$ unary relations $I_1,I_2,\dots,I_{k-1}, S, L, R$ and
  one binary relation $E$.

  Let the root bag be $B_{\mathrm{rt}}$. For each $j\in [k-1]$, we set $I_j(s_j)$
  to true, and add $(s_j,a_{\mathrm{rt},j,\sigma})$ to $E$ for every
  $\sigma\in\{0,1\}^{B_{\mathrm{rt},j}}$. For a bag $B_v$ with parent $B_u$,
  $B_{u,j}$ and $B_{v,j}$ differ in at most one variable for every $j\in[k-1]$.
  Then for two assignments $\sigma\in
  \{0,1\}^{B_{u,j}},\sigma'\in\{0,1\}^{B_{v,j}}$, if they agree on the common
  variables, we add $(a_{u,j,\sigma},a_{v,j,\sigma'})$ to $E$.
  For each clause $c$ in $\psi$, set $S(a_{b(c),j,\sigma})$ to true for
  $\sigma\in\{0,1\}^{B_{b(c),j}}$ satisfying at least one literal in $c$. If a bag
  $v$ has no clause mapped to it by $b$, we set $S(a_{v,j,\sigma})$ to true for
  all $j\in[k-1], \sigma\in\{0,1\}^{B_{v,j}}$. Finally, for each join bag, we
  arbitrarily fix the order of its two children. After that, we make $L$ true for
  all $a_{v,\star,\star}$ such that $B_v$ is the root bag, the first or the unique
  child of its parent bag, and $R$ true if and only if $L$ is false.

  Now we define the formula.
  Before we start, we first define an operation $\adv_{D} (D\in \{L,R\})$. For a
  formula $\phi$ over $k-1$ free variables $X_{\overline k}$, $\adv_D\phi$ is a
  formula over the same set of variables, such that for any assignment
  $\alpha\in\dom{G}^{X_{\overline k}}$, $\adv_{D}\phi(\alpha)$ is true if and only
  if there exists another $\alpha'\in\dom{G}^{X_{\overline k}}$ such that
  $\phi(\alpha')$ holds and for every $j\in[k-1]$, $(\alpha(x_j),\alpha'(x_j))\in
  E$ and $D(\alpha'(x_j))$ both hold. We define this formula incrementally. Let
  $\adv_D^0\phi=\phi$, and for $i\in [k-1]$,
  \begin{align*}
    \adv_{D}^i\phi
    &= \exists x_{k}.\,\bigl(D(x_{k})\land E(x_i,x_{k}) \land
    \exists x_i.\,\bigl((x_i=x_{k})\land\adv_{D}^{i-1}\phi\bigr)\bigr).
  \end{align*}
  Then $\adv_{D}\phi=\adv_{D}^{k-1}\phi$. Now for each bag $B_v$, we let $\phi_v$
  be a formula over $k-1$ free variables $X_{\overline k}$, defined as
  follows: if $v$ is a leaf bag, we let
  $\phi_v(x_1,\dots,x_{k-1})=\bigvee_{j=1}^{k-1} S(x_j)$; otherwise, we let
  \[
    \phi_v(x_1,\dots,x_{k-1})= \bigwedge_{u\in
    \child{v}}\adv_{D_u}\phi_{u}(x_1,\dots,x_{k-1})\wedge \bigvee_{j=1}^{k-1}
    S(x_j),
  \]
  where $D_u=L$ if $u$ is the first or unique child of $v$ or $D_u=R$
  otherwise. Finally, we define the overall formula to check to be
  \[
    \phi=\exists x_1\dots\exists x_{k-1}.\,\left(\bigwedge_{j=1}^{k-1} I_j(x_j)\wedge
    \adv_L\phi_{\mathrm{rt}}(x_1,\dots,x_{k-1})\right).
  \]

  We first analyze $|\phi|$ and $m$. The number of bags in a nice tree
  decomposition is $O(pt)$. To assign each clause to a distinct bag, we add at
  most one bag copy per clause. This adds $O(t^3)$ bags so the total number of
  bags is $O(t^3)$.
  Since for each bag we create $(k-1)2^{\lceil \frac{p+1}{k-1}\rceil}$ vertices,
  in addition to $k-1$ vertices $s_1,\dots,s_{k-1}$, the total number of vertices
  is $O_k(2^{\frac{p}{k-1}}t^3)$.
  For every $j$, $s_j$ has $O(2^{\frac{p}{k-1}})$ outgoing edges. For every
  $v,j,\sigma$, $a_{v,j,\sigma}$ has at most $2$ outgoing edges, which happens
  when $B_v$ is a bag forgetting a variable in $P_j$, or when $B_v$ is a join bag.
  Therefore, $m=O_k(2^{\frac{p}{k-1}}t^3)$. For the formula length, we first
  observe for any $\varphi$, the length of $\adv_{D}\varphi$ is
  $|\varphi|+O(k)$. Therefore, for every $v$, we have
  $|\phi_v|=O(k)+\sum_{u\in\child{v}}\left(|\phi_u|+O\left(k\right)\right)$, which
  implies $\phi_v$ has length $O(k)$ times the number of bags in the subtree
  rooted at $v$. Then as a consequence, $|\phi|=O_k(t^3)$.

  We now argue $\psi$ is satisfiable if and only if $G\models\phi$. For
  sufficiency, suppose $G\models\phi$.
  We first select an assignment to each quantified variable in the syntax tree
  witnessing $G\models\phi$. Then for each bag $B_v$, let the quantified
  assignment to $X_{\overline k}$ before $\phi_v$ be $\alpha_v$.
  Now we first prove the following claim, which implies $\alpha_v$ defines an assignment
  to all variables in $B_v$, denoted by $\sigma_v$.
  \begin{claim*}
    $\alpha_v(x_j)=a_{v,j,\sigma}$ for some assignment
    $\sigma\in \{0,1\}^{B_{v,j}}$.
  \end{claim*}
  First, this is true for the root bag $B_{\mathrm{rt}}$.
  Because the outermost quantified assignment to $x_{j}$ is forced to be $s_j$ and
  $\adv_L\phi_{\mathrm{rt}}(s_1,\dots,s_{k-1})$ is true, we know
  $(s_j,\alpha_{\mathrm{rt}}(x_j))\in E$ for every $j\in[k-1]$, and by the
  construction of $E$, $\alpha_{\mathrm{rt}}(x_j)=a_{\mathrm{rt},j,\sigma}$ for
  some $\sigma \in \{0,1\}^{B_{\mathrm{rt},j}}$. Now suppose we have arrived at a
  bag $B_u$ with parent $B_v$ and the claim holds for $B_v$. Then since
  $\adv_{D_u}\phi_u(\alpha_v)$ is true, we know $(\alpha_v(x_j),\alpha_u(x_j))\in
  E$ and $D_u(\alpha_u(x_j))$ is true for every $j\in[k-1]$, and since
  $\alpha_v(x_j)=a_{v,j,\sigma}$ for some $\sigma$ by the induction hypothesis, we
  know from the construction that $\alpha_u(x_j)$ must be $a_{u,j,\sigma'}$ for
  some $\sigma'$. This proves the claim.
  Moreover, $\sigma$ and $\sigma'$ agree on common variables and all the bags
  containing a certain variable are connected, so we can conclude that all the
  $\alpha_v$ define an assignment to all variables in $\psi$, which we denote by
  $\sigma_\psi$. Now we can see $\sigma_{\psi}$ is a satisfying assignment to
  $\psi$ because for each clause $c$ the disjunction of $S$ predicates at the bag
  $B_{b(c)}$ makes sure $c$ is satisfied.

  Conversely, suppose $\psi$ is satisfiable with a satisfying assignment
  $\sigma_{\psi}$. Then we consider the execution of model checking $\phi$, and
  initially we set $x_{j}$ to $s_j$ for every $j\in [k-1]$. Then for each bag
  $B_v$, we set $\alpha_v(x_j)=a_{v,j,\sigma_{\psi}|_{B_{v,j}}}$ for every $j\in
  [k-1]$. Under these assignments, $\phi_v$ is true for every leaf bag $B_v$. Then
  by induction, if $u$ is a child of $v$, then we know $\phi_u(\alpha_u)$ is true,
  along with the fact that $(\alpha_v(x_j),\alpha_u(x_j))\in E$ and
  $D_u(\alpha_u(x_j))$ is true we have $\adv_{D_u}\phi_u(\alpha_v)$ is true. The
  disjunction of $S$ predicates at the bag $B_v$ is also satisfied because
  $\sigma_{\psi}$ is a global satisfying assignment.
  Finally it follows that $\phi_{\mathrm{rt}}(\alpha_{\mathrm{rt}})$ holds, and
  since $(s_j,\alpha_{\mathrm{rt}}(x_j))\in E$ and $L(\alpha_{\mathrm{rt}}(x_j))$
  holds for every $j\in[k-1]$, we conclude
  $\adv_L\phi_{\mathrm{rt}}(s_1,\dots,s_{k-1})$ is true, along with the fact
  $I_j(s_j)$ holds we have $G\models\phi$.

  Finally, we argue $\phi\in \efokt$ and is negation-free. The latter point is
  trivial to see.
  For the former point, from the construction, we can see that the only
  disjunctions are in the form of $\bigvee_{j=1}^{k-1} S(x_j)$, so the formula is
  already irreducible. Furthermore, it is easy to check the only conjunction
  subformulas with two non-quantifier-free operands are $\phi_v$ for every join
  bag $B_v$, and the two quantified subformulas are in the form of
  $\adv_{D_u}\phi_u$ where the outermost quantifier is always $\exists x_k$.
\end{proof}

Now it remains to show the other direction by establishing the lemma below.
\begin{lemma}\label{lem:tw-to-efok}
  If there exists $\eps > 0$ such that there exists an algorithm that takes as
  input a CNF formula $\psi$ and a tree decomposition of its primal graph of width
  $p$, and decides its satisfiability in time $(2-\eps)^{p}|\psi|^{O(1)}$, then
  there exist $\eps' > 0, k_0 > 2$ such that there exists an algorithm which, for
  all fixed $k \ge k_0$, takes as input a structure $G$ and an $\efok$
  formula $\phi$ and decides whether $G \models \phi$ in time
  $m^{(1-\eps')k}|\phi|^{O(1)}$.
\end{lemma}

\begin{proof}
  Suppose we have an algorithm that takes as input a CNF formula $\psi$ and a tree
  decomposition of its primal graph of width $p$ and can decide whether $\psi$ is
  satisfiable in time $(2-\eps)^{p}|\psi|^{O(1)}$. Fix a vocabulary with
  predicates of maximum arity $r$, for $r$ some fixed constant. We will construct
  from $G,\phi$ a CNF formula $\psi$ that has the following
  properties:
  \begin{enumerate}
    \item $\psi$ is satisfiable if and only if $G\models\phi$.
    \item $\psi$ has size $O_k(|\phi|m^r\log m)$ and can be constructed in time
      $O_k(|\phi|m^r\log m)$.
    \item For the primal graph of $\psi$, a tree decomposition of width $p\leq
      k\lceil\log n\rceil+2\leq k\log m+k+2$ can be constructed in time
      $O_k(|\phi|\log m)$.
  \end{enumerate}
  Let us first explain why the construction above implies the lemma. Given
  $G,\phi$ we construct the formula $\psi$ and its tree decomposition in time
  $O_k(|\phi|m^r\log m)$.
  We then execute the hypothetical \sat{} algorithm to decide if $G\models\phi$.
  Choose a constant $c\geq 1$ such that its running time is $(2-\eps)^p|\psi|^c$.
  We may assume $0<\eps<1$, and set $\delta=1-\log(2-\eps)$, so that $0<\delta<1$
  and $2-\eps=2^{1-\delta}$. The running time of this step (excluding an $O_k(1)$
  factor) is at most
  \[
    m^{k(1-\delta)+rc}|\phi|^c(\log m)^c
    \leq m^{k(1-\delta)+(r+1)c}|\phi|^c.
  \]
  We set $\eps'=\delta/2$ and $k_0=\lceil 2(r+1)c/\delta\rceil$. Then for $k\ge
  k_0$, this bound is at most $O_k(m^{(1-\eps')k}|\phi|^c)$. Recall that the
  construction takes only $O_k(|\phi|m^r\log m)$ time, so for each fixed $k\ge k_0$,
  the whole procedure runs in time $m^{(1-\eps')k}|\phi|^{O(1)}$.

  Let us now explain how to construct $\psi$ from $G,\phi$. For each node $v$ in
  the syntax tree, we introduce a variable $d_v$, and for each $i\in [k]$, if $v$
  is a quantifier node $\exists x_i$, we introduce $\lceil\log n\rceil$ variables
  $y_{v,i,s}$ where $s\in[\lceil\log n\rceil]$; otherwise, we set
  $y_{v,i,s}=y_{\parent{v},i,s}$ for all $s\in[\lceil\log n\rceil]$.
  We also define the parent of the root node $\mathrm{rt}$ as $\emptyset$, and introduce
  $y_{\emptyset,i,s}$ for all $i\in[k], s\in[\lceil\log n\rceil]$. For
  simplicity, we will use $\bm y_{v,i}$ to denote all variables of the form
  $y_{v,i,\star}$.

  Intuitively, the $y$ variables encode the quantified assignments of
  $x_1,\dots,x_k$, and $d$ variables encode whether the subformula defined by the
  corresponding node is forced to be satisfied. We now add clauses ensuring that,
  whenever $d_v=1$, $\phi_v$ holds under the quantified assignment
  encoded by $\bm y_{{v},\star}$.
  We first add a single clause $d_{\mathrm{rt}}$ to ensure that the formula is
  satisfied.
  Before describing the clauses, we define some notation and operations. For a
  node $v$ in the syntax tree, $r'\le r$ and a list of $r'$ variables
  $x_{i_1},\ldots,x_{i_{r'}}$, we can decode an assignment $\sigma$ to $\bm
  y_{v,i_1},\dots,\bm y_{v,i_{r'}}$ as an $r'$-tuple of elements of $\dom{G}$,
  which we denote by $\tup{\sigma}$. Let $\tup{\sigma}=\emptyset$ if $\sigma$ does
  not encode a valid tuple. Moreover, we can construct a clause ensuring $\bm
  y_{v,i_1},\ldots,\bm y_{v,i_{r'}}$ cannot take the assignment $\sigma$, which we
  denote by $(\bm y_{v,i_1},\ldots,\bm y_{v,i_{r'}})\ne \sigma$. Now we add
  clauses based on the types of nodes.
  \begin{description}
    \item[{\clausetarget[tw]{Domain}}] For each assignment $\sigma$ to $\bm
      y_{v,i}$ such that $\tup{\sigma}=\emptyset$, add a clause $(\bm y_{v,i})\ne
      \sigma$.
    \item[{\clausetarget[tw]{Quantifier}}] Let $u$ be its unique child; add a
      clause $d_{{v}} \implies d_u$.
    \item[{\clausetarget[tw]{Conjunction}}] For each $u\in\child{v}$, add a
      clause $d_{v} \implies d_u$.
    \item[{\clausetarget[tw]{Disjunction}}] Add a clause $d_{v} \implies
      \bigvee_{u\in\child{v}} d_u$.
    \item[{\clausetarget[tw]{Literal}}] Suppose it is a literal of arity $r'\le
      r$ applied to variables $x_{i_1},\ldots,x_{i_{r'}}$. For each of the at most
      $O(n^{r'})=O(m^{r'})$ possible assignments $\sigma$ such that
      $\tup{\sigma}=\emptyset$ or $\tup{\sigma}$ does not satisfy the literal, we
      add a clause $d_v\implies (\bm y_{v,i_1},\ldots,\bm y_{v,i_{r'}})\ne
      \sigma$.
  \end{description}
  This concludes the construction of $\psi$. The most expensive step
  is~\clauseref[tw]{Literal}, creating up to $O(m^r)$ clauses of length $O(r\log
  n)$ each. Therefore, the total size of the constructed formula is $O_k(|\phi|m^r
  \log m)$ as promised.

  We first argue that we can construct a tree decomposition of the claimed width
  for the primal graph of $\psi$. The construction is as follows: for each node
  $v$ of the syntax tree, we create a bag $B_v$ containing $d_v$, $d_u$ for
  $u\in\child{v}$ and all $\bm y_{v,\star}$.
  Then if in the syntax tree $v$ is connected to $u$, we connect $B_v$ to $B_u$.
  It is easy to see that each bag has at most $k\lceil\log n\rceil + 3$ variables
  and each clause is covered by some bag. For each $d_v$, it appears in $B_v$ and
  $B_{\parent{v}}$ only. For each $y_{\star,i,\star}$ variable, it is introduced
  at some quantifier node binding $x_i$ (or root), and is kept in all bags of the
  subtree rooted at this node until some other $\exists x_i$ nodes appear.
  Therefore, the tree decomposition is valid.

  Finally, let us argue why $\psi$ is satisfiable if and only if $G\models
  \phi$.
  Suppose $\psi$ is satisfiable. For each quantifier node $v$ binding $x_i$, we
  interpret the assignment to $\bm y_{v,i}$ as an assignment to $x_i$.
  Under such assignments to quantified variables, we claim for each node $v$
  with $d_v=1$, the subformula rooted at $v$ is satisfied. This is
  trivially true for literal nodes. Suppose by induction that it is true for all
  children $u$ of node $v$ with $d_u=1$. Then,
  \begin{itemize}
    \item If $v$ is some $\exists x_i$, then its unique child $u$ has $d_u=1$,
      and thus the subformula $\phi_u$ rooted at $u$ is satisfied by
      the quantified assignment of $x_i$, so $\phi_v=\exists x_i.\,\phi_u$ is
      true.
    \item If $v$ is a conjunction, then all its children $u$ have $d_u=1$, so
      all $\phi_u$ are satisfied, and thus
      $\phi_v=\bigwedge_{u\in\child{v}}\phi_u$ is satisfied. The disjunction
      case is similar.
  \end{itemize}
  Thus by induction, the claim is true for the root node, and thus $G\models\phi$.
  Conversely, we take an arbitrary assignment to every quantifier node witnessing
  $G\models\phi$, and process from bottom to top.
  For each literal node $v$, we set $d_v=1$ if the literal is satisfied
  under the quantified assignment and $d_v=0$ otherwise. For each quantifier node
  $v$ binding $x_i$, we set $d_v=d_u$ where $u$ is its unique child and set $\bm
  y_{v,i}$ to the quantified assignment of $x_i$ at this node.
  For each connective node $v$ with children $u_1,u_2$, we set $d_v=d_{u_1}\wedge
  d_{u_2}$ if $v$ is a conjunction, and $d_v=d_{u_1}\vee d_{u_2}$ if $v$ is a
  disjunction.
  Then we set remaining $y$ variables arbitrarily as long as each set $\bm
  y_{\star,\star}$ encodes a valid domain element. It is easy to see that all
  clauses in $\psi$ are satisfied under this assignment. Therefore, $\psi$ is
  satisfiable if and only if $G\models\phi$.
\end{proof}

\section{On path-like formulas}\label{sec:elq}

In this section, we establish analogous results to those in the treewidth case.
As mentioned in the introduction, we define the \elq{} fragment $\efokp$ to
capture the intuition that \emph{satisfiability can be witnessed by a single
path of quantifier nodes in the syntax tree}.
An $\efokp$ formula does not necessarily belong to $\efokt$, and $\efokp$,
$\efokt$ are syntactically incomparable. However, just as for $\efokt$, we show
$\efokp$ can also be model-checked in time $O_k(n^{k-2}m|\phi|)$. We then
connect the hardness of improving this result to \pwseth{}, and show one can do
$m^{k-1-\eps}|\phi|^{O(1)}$ model checking for $\efokp$ if and only if \pwseth{}
fails. We first define the \elq{} fragment formally and show the model-checking
algorithm for it.
\begin{definition}[$k$-variable \elq{} fragment]\label{def:elq}
  The $k$-variable \elq{} fragment $\efokp$ consists of the $\efok$ formulas such
  that for every conjunctive subformula $\phi_1\land \phi_2$, at least one of
  $\phi_1$ and $\phi_2$ is quantifier-free.
\end{definition}
\begin{theorem}\label{thm:lq-fast}
  For every $k\ge 3$, there is an algorithm solving $\mc{\efokp}$ in time
  $O_k(n^{k-2}m|\phi|)$.
\end{theorem}
\begin{proof}
  Suppose we arrive at a node $v$ in the syntax tree of $\phi$, and we have
  already computed $\lambda_u$ for quantifier nodes $u$ strictly below $v$.
  We consider the witness of satisfaction of $\hphi_v$ defined as follows. A
  subtree of $\hphi_v$ is a \emph{witness tree} if it has the same root as
  $\hphi_v$, and in the subtree every disjunction node has one child and every
  conjunction node has two children.
  By definition, $\alpha\models \hphi_v$ if and only if there exists a
  witness tree where every literal is satisfied under $\alpha$.
  Since the formula is in $\efokp{}$, each witness tree contains at most one
  $\lambda_u$ predicate. Therefore, we can for each variable $x_j$ check whether
  there is a witness tree whose unique $\lambda_u$ has $u$ binding $x_j$.
  To check this, we can simply set all the other $\lambda_w$ predicates where $w$
  does not bind $x_j$ to $\bot$ and let the resulting formula be $\hphi_v^{(j)}$.
  In $\hphi_v^{(j)}$ all the $\lambda_u$ predicates are over $X_{\overline j}$, so
  we can employ the procedure in~\cref{lem:alg-uq-mc} to compute the \satab{} for
  $\exists x_i.\,\hphi_v^{(j)}$. Since
  $(\alpha\models\hphi_v)\Leftrightarrow(\bigvee_{j=1}^k
  \alpha\models\hphi_v^{(j)})$, the final $\lambda_v$ will be the disjunction of
  all the tables obtained from each $x_j$.
  For each node we invoke $k$ times the algorithm in~\cref{lem:alg-uq-mc}, and the
  overall time is still $O_k(n^{k-2}m|\phi|)$.
  See below for a demonstrative example.
  
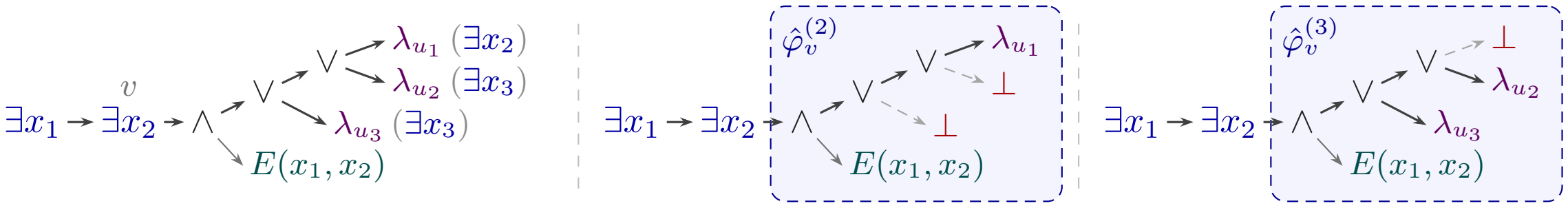
\[
    \begin{tikzpicture}[
        x=1.22cm, y=1.45cm,
        baseline=(a1.base),
        quant/.style={inner sep=1.5pt, font=\small, text=blue!65!black},
        conn/.style={inner sep=1.5pt, font=\small, text=black!85},
        atom/.style={inner sep=1.5pt, font=\footnotesize, text=teal!60!black, anchor=west},
        qleaf/.style={inner sep=1.5pt, font=\footnotesize, text=violet!75!black, anchor=west},
        bot/.style={inner sep=1.5pt, font=\footnotesize, text=red!65!black, anchor=west},
        spine/.style={-{Stealth[length=3.6pt,width=2.5pt]}, semithick, black!75},
        leaf/.style={-{Stealth[length=3.6pt,width=2.5pt]}, black!55},
        masked/.style={-{Stealth[length=3.6pt,width=2.5pt]}, densely dashed, black!35},
        lbl/.style={inner sep=1pt, font=\footnotesize, text=black!55},
        sublbl/.style={inner sep=1pt, font=\footnotesize, text=black!55}
      ]
      \begin{scope}[shift={(0,0)}]
        \node[quant] (q1) at (0, -0.06)     {$\exists x_1$};
        \node[quant] (q2) at (0.76, -0.06)  {$\exists x_2$};
        \node[sublbl, above=0pt of q2]      {$v$};
        \node[conn]  (c1) at (1.34, -0.06)  {$\land$};
        \node[atom]  (a1) at (1.66, -0.35)  {$E(x_1,x_2)$};
        \node[conn]  (c2) at (1.82,  0.14)  {$\lor$};
        \node[conn]  (c3) at (2.32,  0.34)  {$\lor$};
        \node[qleaf] (u1) at (2.78,  0.48)  {$\lambda_{u_1}\,{\color{black!45}(}{\color{blue!65!black}\exists x_2}{\color{black!45})}$};
        \node[qleaf] (u2) at (2.78,  0.20)  {$\lambda_{u_2}\,{\color{black!45}(}{\color{blue!65!black}\exists x_3}{\color{black!45})}$};
        \node[qleaf] (u3) at (2.32, -0.08)  {$\lambda_{u_3}\,{\color{black!45}(}{\color{blue!65!black}\exists x_3}{\color{black!45})}$};

        \draw[spine] (q1) -- (q2);
        \draw[spine] (q2) -- (c1);
        \draw[spine] (c1) -- (c2);
        \draw[spine] (c2) -- (c3);
        \draw[spine] (c3) -- (u1.west);
        \draw[spine] (c3) -- (u2.west);
        \draw[spine] (c2) -- (u3.west);
        \draw[leaf]  (c1) -- (a1.west);
      \end{scope}

      \draw[dashed, black!25] (4.30, -0.50) -- (4.30, 0.66);

      \begin{scope}[shift={(4.72,0)}]
        \node[quant] (q1) at (0, -0.06)     {$\exists x_1$};
        \node[quant] (q2) at (0.76, -0.06)  {$\exists x_2$};
        \node[conn]  (c1) at (1.34, -0.06)  {$\land$};
        \node[atom]  (a1) at (1.66, -0.35)  {$E(x_1,x_2)$};
        \node[conn]  (c2) at (1.82,  0.14)  {$\lor$};
        \node[conn]  (c3) at (2.32,  0.34)  {$\lor$};
        \node[qleaf] (u1) at (2.78,  0.48)  {$\lambda_{u_1}$};
        \node[bot]   (u2) at (2.78,  0.20)  {$\bot$};
        \node[bot]   (u3) at (2.32, -0.08)  {$\bot$};

        \draw[spine]  (q1) -- (q2);
        \draw[spine]  (q2) -- (c1);
        \draw[spine]  (c1) -- (c2);
        \draw[spine]  (c2) -- (c3);
        \draw[spine]  (c3) -- (u1.west);
        \draw[masked] (c3) -- (u2.west);
        \draw[masked] (c2) -- (u3.west);
        \draw[leaf]   (c1) -- (a1.west);

        \begin{pgfonlayer}{background}
          \node[draw=blue!55!black, fill=blue!5, fill opacity=0.80,
            densely dashed, rounded corners=4pt, inner sep=3.5pt,
          fit=(c1) (a1) (c2) (c3) (u1) (u2) (u3)] (box2) {};
        \end{pgfonlayer}
        \node[font=\footnotesize, text=blue!55!black, anchor=north west, inner sep=3pt]
        at (box2.north west) {$\hphi_v^{(2)}$};
      \end{scope}

      \draw[dashed, black!25] (8.24, -0.50) -- (8.24, 0.66);

      \begin{scope}[shift={(8.66,0)}]
        \node[quant] (q1) at (0, -0.06)     {$\exists x_1$};
        \node[quant] (q2) at (0.76, -0.06)  {$\exists x_2$};
        \node[conn]  (c1) at (1.34, -0.06)  {$\land$};
        \node[atom]  (a1) at (1.66, -0.35)  {$E(x_1,x_2)$};
        \node[conn]  (c2) at (1.82,  0.14)  {$\lor$};
        \node[conn]  (c3) at (2.32,  0.34)  {$\lor$};
        \node[bot]   (u1) at (2.78,  0.48)  {$\bot\vphantom{\lambda_{u_1}}$};
        \node[qleaf] (u2) at (2.78,  0.20)  {$\lambda_{u_2}$};
        \node[qleaf] (u3) at (2.32, -0.08)  {$\lambda_{u_3}$};

        \draw[spine]  (q1) -- (q2);
        \draw[spine]  (q2) -- (c1);
        \draw[spine]  (c1) -- (c2);
        \draw[spine]  (c2) -- (c3);
        \draw[masked] (c3) -- (u1.west);
        \draw[spine]  (c3) -- (u2.west);
        \draw[spine]  (c2) -- (u3.west);
        \draw[leaf]   (c1) -- (a1.west);

        \begin{pgfonlayer}{background}
          \node[draw=blue!55!black, fill=blue!5, fill opacity=0.80,
            densely dashed, rounded corners=4pt, inner sep=3.5pt,
          fit=(c1) (a1) (c2) (c3) (u1) (u2) (u3)] (box3) {};
        \end{pgfonlayer}
        \node[font=\footnotesize, text=blue!55!black, anchor=north west, inner sep=3pt]
        at (box3.north west) {$\hphi_v^{(3)}$};
      \end{scope}
    \end{tikzpicture}\qedhere
  \]
\end{proof}

Now it remains to establish the equivalence between improving the model-checking
algorithm for $\efokp$ and the failure of \pwseth{}
(\cref{thm:fokp-mc-hard-equivalence}, restated below).
\fokpEquiv*

Similar to the treewidth case, we first show the reduction from satisfiability
to model checking.
By observing the proof structure for~\cref{lem:tw-sattofo}, we can see the same
construction can be applied to the path decomposition of a CNF instance,
choosing the first bag as a root. Since in a path decomposition there is no join
node, no conjunction connects two quantified subformulas. This means the
resulting formula is in not only $\efokt$ but also $\efokp$. We state the lemma
below and omit the proof.
\begin{lemma}\label{lem:pw-sattofo}
  If there exist $\eps>0, k\ge 3$ such that there exists an algorithm that takes
  as input a structure $G$ and a formula $\phi\in \efokp \cap \efokt$ and decides
  whether $G\models\phi$ in time $m^{k-1-\eps}|\phi|^{O(1)}$, then there exists
  $\eps'>0$ such that given a 3-CNF formula $\psi$ and a path decomposition of
  the primal graph of $\psi$ of width $p$, the satisfiability of $\psi$ can be
  determined in time $(2-\eps')^{p}|\psi|^{O(1)}$.
\end{lemma}

Now it remains to handle the reverse direction. One observation is that at any
conjunction node, if any child is quantifier-free, by converting it to a CNF
form, we can check the satisfiability of that child without really traversing
its syntax tree.
Unfortunately, even with this observation, the construction
in~\cref{lem:tw-to-efok} does not trivially extend to $\efokp$ formulas, because
the syntax tree of an $\efokp$ formula may contain disjunctions with two
quantified branches that would still produce a tree decomposition instead of a
path decomposition.
However, due to the argument about witness tree from~\cref{thm:lq-fast}, if the
$\efokp$ formula is satisfiable, there must be a single root-to-leaf quantifier
path witnessing it. We will then build a CNF formula \textit{guessing} the path,
and make sure the path is indeed a witness of satisfaction. Now we present and
prove the lemma.
\begin{lemma}\label{lem:pw-to-efokp}
  Suppose there is an algorithm that takes as input a CNF formula $\psi$ and a
  path decomposition of its primal graph of width $p$, and decides whether $\psi$
  is satisfiable in time $(2-\eps)^p|\psi|^{O(1)}$ for some $\eps>0$. Then there
  exist $\eps'>0$ and $k_0>2$ such that for each fixed $k\ge k_0$, there is an
  algorithm that takes as input a structure $G$ and an $\efokp$
  formula $\phi$ and decides whether $G\models\phi$ in time
  $m^{(1-\eps')k}|\phi|^{O(1)}$.
\end{lemma}
\begin{proof}
  Given a formula $\phi\in \efokp$ and a structure $G$, we construct a
  CNF formula $\psi$ and a path decomposition with the following properties:
  \begin{enumerate}
    \item $\psi$ is satisfiable if and only if $G\models\phi$.
    \item $\psi$ has size $O_k(|\phi|^3m^r\log m)$ and can be constructed in
      $O_k(|\phi|^3m^r\log m)$ time.
    \item A path decomposition of the primal graph of $\psi$ of width $p\le
      k\log m+2\log|\phi|+O(k)$ can be constructed in $O_k(|\phi|^3\log^2 m)$
      time.
  \end{enumerate}
  Let us first explain why the construction above implies the lemma. Given
  $G,\phi$ we construct the formula $\psi$ and its path decomposition in time
  $O_k(|\phi|^3m^r\log m)$. We then execute the hypothetical \sat{} algorithm to
  decide if $G\models\phi$. Choose a constant $c\ge 1$ such that its running
  time is $(2-\eps)^p|\psi|^c$. We may assume $0<\eps<1$, and set
  $\delta=1-\log(2-\eps)$, so that $0<\delta<1$ and $2-\eps=2^{1-\delta}$. The
  running time of this step (excluding an $O_k(1)$ factor) is at most
  \[
    m^{k(1-\delta)+rc}|\phi|^{3c+2}(\log m)^c
    \le m^{k(1-\delta)+(r+1)c}|\phi|^{3c+2}.
  \]
  We set $\eps'=\delta/2$ and $k_0=\lceil 2(r+1)c/\delta\rceil$. Then for $k\ge
  k_0$, this bound is at most $O_k(m^{(1-\eps')k}|\phi|^{3c+2})$. Recall that
  the construction takes only $O_k(|\phi|^3m^r\log m)$ time, so for each fixed
  $k\ge k_0$, the whole procedure runs in time $m^{(1-\eps')k}|\phi|^{O(1)}$.

  Now we give the construction of $\psi$. We index nodes in the syntax tree of
  $\phi$ with integers $\{0,\ldots,t-1\}$, where $t\le |\phi|$. Without loss of
  generality, we assume $n\ge 2, t\ge 2$. Let $h\le |\phi|$ be the height of the
  syntax tree, and suppose that the levels of the syntax tree are numbered
  $\{1,\ldots,h\}$ with the root being at level $1$.
  For each level $j\in[h]$, we introduce $\lceil\log t \rceil$ variables
  $p_{j,s}$, where $s\in[\lceil\log t \rceil]$ and a variable $d_j$.
  For each $i\in [k]$ associated with level $j$, we introduce $\lceil\log
  n\rceil$ variables $y_{j,i,s}$ where $s\in[\lceil\log n\rceil]$ and a variable
  $q_{j,i}$.
  For simplicity, we denote $p_{j,\star}$ variables as $\bm p_j$ and
  $y_{j,i,\star}$ variables as $\bm y_{j,i}$, respectively.

  Intuitively, these variables allow us to encode the execution of a
  non-deterministic model-checking algorithm for $G\models\phi$. Such an
  algorithm would start at the root and move lower in the tree at each step
  guessing the values of existentially quantified variables and also for each
  $\lor$ node guessing which of its children to satisfy. The algorithm would
  then need to keep track of the guessed assignment to $k$ variables (which
  takes $k\log n$ bits, encoded by $y$ variables) and the current position on
  the tree (which takes $\log t$ bits, encoded by $p$ variables).
  We now need to add constraints to ensure that the values given to the
  variables of $\psi$ correspond to a correct accepting execution of the
  algorithm. Before we start, we define the following notation and primitive
  operations:
  \begin{enumerate}
    \item Fix $j\in[h]$. An assignment $\sigma$ to $\bm p_j$ can be decoded as
      an index from $\{0,\ldots,2^{\lceil\log t\rceil}-1\}$. We can then locate
      this node in the syntax tree, and denote it by $\node{\sigma}$. If no such
      node exists, we denote $\node{\sigma}=\emptyset$. Moreover, for any
      assignment $\sigma$, we can construct a clause of size $O(\log t)$
      ensuring that $\bm p_j$ cannot take assignment $\sigma$, which we denote
      by $\bm p_j\ne \sigma$.
    \item Fix $j\in[h]$, $r'\le r$ and a list of $r'$ variables
      $x_{i_1},\ldots,x_{i_{r'}}$, in the same way as we do
      in~\cref{lem:tw-to-efok}, we can decode an assignment $\sigma$ to $\bm
      y_{j,i_1},\dots,\bm y_{j,i_{r'}}$ as an $r'$-tuple of elements of
      $\dom{G}$, which we denote by $\tup{\sigma}$. Let $\tup{\sigma}=\emptyset$ if
      $\sigma$ does not encode a valid tuple. Moreover, we can construct a clause
      of size $O(r'\log n)$ ensuring $\bm y_{j,i_1},\ldots,\bm y_{j,i_{r'}}$
      cannot take the assignment $\sigma$, which we denote by $(\bm
      y_{j,i_1},\ldots,\bm y_{j,i_{r'}})\ne \sigma$.
    \item Fix $j\in [h]$, consider a disjunction of literals $L_1\lor \ldots\lor
      L_w$ that we want the assignments to $\bm y_{j,\star}$ to satisfy, where
      $L_q$ is an $r_q$-ary literal over $x_{i_{q,1}},\ldots,x_{i_{q,r_q}}$.
      Without loss of generality we assume $1\le r_q\le r$.
      We introduce $w$ fresh selector variables $s_1,\ldots,s_w$, and $w+1$
      connector variables $b_0,\ldots,b_w$, and add clauses $b_0$ and $\neg b_w$.
      Then for each $a\in[w]$, we add the clause \(\neg b_{a-1}\lor s_a\lor b_a\).
      We call the clauses above the \emph{selector clauses}. Then for each
      $q\in[w]$ and assignment $\sigma$ to $\bm y_{j,i_{q,1}},\ldots,\bm
      y_{j,i_{q,r_q}}$, if $\tup{\sigma}=\emptyset$ or $\tup{\sigma}$ does not satisfy
      $L_q$, we add the clause $s_q\implies (\bm y_{j,i_{q,1}},\ldots,\bm
      y_{j,i_{q,r_q}})\ne \sigma$. In total, we introduce $O(w)$ fresh helper
      variables, and construct $O(wn^r)$ clauses. We denote the resulting set of
      clauses by $\satis{L_1,\ldots,L_w}$. Moreover, for any conjunction $P$ of
      Boolean literals, we use $P\implies \satis{L_1,\ldots,L_w}$ to denote the
      set of clauses obtained by adding $\neg P$ to all clauses in
      $\satis{L_1,\ldots,L_w}$. We remark that in every $\satis{L_1,\ldots,L_w}$
      construction we use fresh helper variables.
  \end{enumerate}

  Now we construct the following constraints:
  \begin{description}
    \item[\clausetarget{Height}] For each $j\in[h]$ consider $\bm p_{j}$. For
      each assignment $\sigma$ to $\bm p_j$, if $\node{\sigma}=\emptyset$ or
      $\node{\sigma}$ is not at level $j$, we add the clause $d_j\implies \bm
      p_j\ne \sigma$. The total number of clauses of this type is $O(ht) =
      O(|\phi|^2)$.
    \item[\clausetarget{Domain}] For each $j\in [h]$ and $i\in[k]$ consider $\bm
      y_{j,i}$. For each assignment $\sigma$ to $\bm y_{j,i}$ such that
      $\tup{\sigma}=\emptyset$, we add the clause $\bm y_{j,i}\ne \sigma$. The
      total number of clauses of this type is $O(hkn) = O_k(|\phi|m)$.

    \item[\clausetarget{Traversal}] For each $j\in[h-1]$ consider $\bm p_{j}$ and
      $\bm p_{j+1}$. For each assignment $\sigma$ to $\bm p_{j}$ and $\sigma'$
      to $\bm p_{j+1}$ such that $\node{\sigma}$ and $\node{\sigma'}$ are at
      levels $j,j+1$ respectively, we add the clause $\bm p_{j}\not=\sigma\lor
      \bm p_{j+1}\ne\sigma'$ if $\node\sigma$ is not the parent of
      $\node{\sigma'}$ or $\node\sigma$ is a conjunction node where
      $\phi_{\node\sigma}$ is not quantifier-free but $\phi_{\node{\sigma'}}$ is
      quantifier-free. The total number of clauses of this type is
      $O(|\phi|^2)$.

    \item[\clausetarget{Quantification}] For each $j\in [h]$ consider $\bm
      p_{j}$ and an assignment $\sigma$, we add a clause $\neg(\bm p_{j}\ne
      \sigma)\implies \neg q_{j,i}$ for each $i\in[k]$ unless $\node\sigma$ is a
      quantifier node binding $x_i$. For each such assignment $\sigma$ this adds
      $k-1$ or $k$ clauses, and in total we add $O(kht) = O_k(|\phi|^2)$.

    \item[\clausetarget{Consistency}] For each $j\in [h-1]$ and $i\in[k]$
      consider $\bm y_{j,i}$ and $\bm y_{j+1,i}$, and for each $s\in [\lceil\log
      n\rceil]$ we add $2$ clauses: $\neg q_{j,i}\implies y_{j,i,s}\lor \neg
      y_{j+1,i,s}$ and $\neg q_{j,i}\implies \neg y_{j,i,s}\lor y_{j+1,i,s}$.
      These are $O(hk\log n) = O_k(|\phi|\log m)$ clauses.

    \item[\clausetarget{Literal}] For each $j\in [h]$ consider $\bm p_{j}$ and
      assignment $\sigma$. We consider the cases where $\node\sigma$ is a
      literal node or a conjunction node.
      If $\node\sigma$ is a literal node or a quantifier-free conjunction node,
      we set $\phi'$ to $\phi_{\node\sigma}$.
      Otherwise, $\node\sigma$ is a conjunction node with $u$ as its
      quantifier-free child, and we set $\phi'$ to $\phi_{u}$.
      Then we know $\phi'$ is composed of up to $O(k^r)$ different literals, and
      we can convert it into a CNF formula, with up to $2^{O(k^r)}$ disjunctions
      of literals. For the $\ell$-th clause $L_{\ell,1}\lor \ldots\lor L_{\ell,
      w_{\ell}}$, where $w_\ell=O(k^r)$, we add the set of clauses $\neg(\bm
      p_{j}\ne \sigma)\land
      d_j\implies \satis{L_{\ell,1},\ldots,L_{\ell,w_{\ell}}}$.
      For each level $j$ and assignment $\sigma$, we add at most
      $2^{O(k^r)}\cdot O(k^r n^r)=O_k(n^r)$ clauses and introduce at most
      $2^{O(k^r)} O(k^r)=O_k(1)$ helper variables. The total number of clauses
      of this type is $O_k(htn^r)=O_k(|\phi|^2m^r)$.
    \item[\clausetarget{Acceptance}] For each $j\in [h-1]$, consider $\bm p_{j}$
      and each assignment $\sigma$ such that $\node\sigma$ is an $\lor$ node, an
      $\exists$ node, or an $\land$ node that is not quantifier-free. Then we
      add a clause $\neg (\bm p_{j}\ne \sigma)\land d_j\implies d_{j+1}$. We
      also add the clause $d_1$. These are at most $O(ht) = O(|\phi|^2)$
      clauses.
  \end{description}

  The construction introduces up to $O_k(|\phi|^2m^r)$ clauses, each of length
  up to $O_k(\log |\phi|+\log m)$, and the largest clauses are the
  \clauseref{Literal} clauses. The most expensive part in terms of construction
  time is also the \clauseref{Literal} clauses.
  For the \clauseref{Literal} clauses, we prepare tables of relation membership
  in $O(m^r)$ time and perform at most $O(|\phi|)$ conversions of
  quantifier-free subformulas to CNF. Each conversion takes $O_k(|\phi|)$ time
  by evaluating the subformula on all Boolean assignments to its atoms. Thus
  $\psi$ has size $O_k(|\phi|^3m^r\log m)$ and can be constructed within the
  same time bound.

  Now we give a path decomposition of the claimed width. We start with bags
  $B_1,\ldots,B_h$. Each $B_j$ contains $\bm y_{j,i},q_{j,i}$ for all $i\in[k]$,
  $\bm p_j$, and $d_j$. If $j<h$, it also contains $\bm p_{j+1}$ and $d_{j+1}$.
  These bags cover all clauses except the \clauseref{Consistency} and
  \clauseref{Literal} clauses and contain all variables except the helper
  variables introduced by $\satis{\cdot}$. For each $j\in[h]$, we insert a
  sequence of bags $D$ after $B_j$. Consider the disjunctions
  $C_1,\ldots,C_{\ell}$ used to construct the \clauseref{Literal} clauses
  $\satis{C_q}$ at level $j$. Suppose the $q$-th disjunction has $w_{q}$
  literals, and let the helper variables introduced by $\satis{C_{q}}$ be
  $s_{q,1},\ldots,s_{q,w_{q}},b_{q,0},\ldots,b_{q,w_{q}}$.
  Then for each $q\in[\ell]$, we append the following bags to $D$:
  $B_j\cup\{b_{q,0},s_{q,1},b_{q,1}\}$, $B_j\cup\{b_{q,1},s_{q,2},b_{q,2}\}$,
  $\ldots$, $B_j\cup\{b_{q,w_{q}-1},s_{q,w_{q}},b_{q,w_{q}}\},B_j$.
  To cover the \clauseref{Consistency} clauses when $j<h$, we append to $D$ another
  $k\lceil\log n\rceil$ bags. In the $(i-1)\lceil\log n\rceil+s$-th of these
  bags, with $i\in[k]$ and $s\in[\lceil\log n\rceil]$, we introduce
  $y_{j+1,i,s}$ and remove $y_{j,i,s-1}$ if $s>1$, or $y_{j,i-1,\lceil\log
  n\rceil}$ if $i>1$ and $s=1$. Then each \clauseref{Consistency} clause is
  covered by the bag that introduces the level-$(j+1)$ variable in it. Each
  variable appears in a contiguous interval of bags, so this gives a valid
  path decomposition. Each inserted bag has at most $|B_j|+3$ variables,
  which gives the claimed width.

  Now we analyze the number of bags to see the time to construct the path
  decomposition. Still, the biggest contribution is from enumerating all the
  helper variables created by \clauseref{Literal} clauses.
  For a total number of $O(|\phi|^2)$ combinations of $j$ and $\sigma$, we
  create $\satis{\cdots}$ clauses where we introduce $O_k(1)$ helper variables.
  Therefore the total number of helper variables is $O_k(|\phi|^2)$, and listing
  them above takes at most $O_k(|\phi|^2)$ bags.
  For the \clauseref{Consistency} clauses, the number of bags we appended is
  linear in the number of clauses, which is $O_k(|\phi|\log m)$.
  In addition to the initial $h$ bags, the total number of bags inserted is
  $O_k(|\phi|^2+|\phi|\log m)$, and since each bag has width $k\log
  m+2\log|\phi|+O(k)$, the total time to construct the path decomposition is
  $O_k(|\phi|^3\log^2 m)$.

  Finally, let us argue $\psi$ is satisfiable if and only if $G\models \phi$.
  Before we start, we first prove the $\satis{\cdot}$ construction is correct.
  \begin{claim}\label{claim:disjunction-satisfaction}
    For each $j\in[h]$ and assignment $\sigma$ to $\bm y_{j,\star}$ such that
    $\alpha=\tup{\sigma}$ is not $\emptyset$, for any clause $C=L_1\lor
    \ldots\lor L_w$ that we introduced $\satis{C}$ for, there exists a
    satisfying assignment for \(\satis{C}\) extending \(\sigma\) if and only if
    there exists $q\in[w]$ such that $\alpha\models L_q$.
  \end{claim}
  \begin{proof}
    We denote the helper variables as $s_1,\ldots,s_w,b_0,\ldots,b_w$. For
    necessity, if $\sigma'$ extending $\sigma$ satisfies $\satis{C}$, then
    $\sigma'(b_0)=1, \sigma'(b_w)=0$. Then consider the
    values of $b_0,\ldots,b_w$ under $\sigma'$; there must exist a $q\in[w]$
    such that $\sigma'(b_{q-1})=1$ and $\sigma'(b_q)=0$,
    and then we know $\sigma'(s_q)=1$, and the implied forbidden-tuple
    clauses lead to $\alpha\models L_q$. For sufficiency, if there exists $q\in
    [w]$ such that $\alpha\models L_q$, then we can set
    $\sigma'(b_\ell)=1$ for $\ell\in[0,q-1]$,
    $\sigma'(b_\ell)=0$ for $\ell\in[q,w]$,
    $\sigma'(s_q)=1$ and $\sigma'(s_\ell)=0$ for
    $\ell\in[w]\setminus\{q\}$, and this will satisfy $\satis{C}$.
  \end{proof}
  We use $B_{\ge j}$ to denote the set of variables that appear in the suffix of
  the path decomposition starting from $B_j$. Also, when we say an assignment to
  a set of variables is satisfying, we mean that it satisfies all clauses that
  are induced by these variables.
  We would like to prove by induction the following:
  \begin{claim}\label{claim:induction-correctness}
    For each $j\in [h]$ and assignment $\sigma$ to $\bm p_{j}$ and $\bm
    y_{j,\star}$, there exists a satisfying extension $\sigma_{\ge j}$ of
    $\sigma$ to $B_{\ge j}$ that sets $d_{j}=1$, if and only if
    $\sigma|_{\bm p_{j}}$ encodes a node $v$ at level $j$ and $\tup{\sigma|_{\bm
    y_{j,\star}}}\models \phi_{v}$.
  \end{claim}

  \begin{proof}
    Suppose we have an assignment $\sigma$ to $\bm p_{j}$ and $\bm y_{j,\star}$.
    Let $v=\node{\sigma|_{\bm p_{j}}}$ and $\alpha=\tup{\sigma|_{\bm
    y_{j,\star}}}$. Now we prove this by induction on decreasing $j$. Note that
    nodes at level $j=h$ must be literals so the induction is valid.

    \textit{Base case}: $v$ is a literal or a quantifier-free $\land$ node at
    level $j$. For sufficiency, suppose $\alpha\models \phi_v$. We now show how
    to extend $\sigma$ to $B_{\ge j}$. First by the argument in the proof
    of~\cref{claim:disjunction-satisfaction}, we extend $\sigma$ to a
    satisfying assignment that additionally assigns the helper variables
    introduced by $\neg(\bm p_{j}\ne \sigma|_{\bm p_{j}})\land d_j \implies
    \satis{\cdot}$. Then we set $d_j=1$, $q_{j,i}=0$ for every
    $i\in[k]$, and remaining helper variables created for level $j$ to $0$.
    For each $j'>j$, set $d_{j'}=0$, and for each $i\in[k]$ set
    $q_{j',i}=0$ and $\bm y_{j',i}=\bm y_{j,i}, \bm p_{j'}=\bm p_{j}$,
    and all the helper variables created for level $j'$ to $0$. This way we
    have a full $\sigma_{\ge j}$. Consider each level $j'$. For
    \clauseref{Traversal} clauses, since we assign $\bm p_{j'}$ to a node that
    is in level $j\not=j'$, no conflict can arise. Other clauses are trivially
    satisfied. Therefore $\sigma_{\ge j}$ is a satisfying assignment for $B_{\ge
    j}$.
    For the converse direction, suppose we have a satisfying extension
    $\sigma_{\ge j}$ of $\sigma$ to $B_{\ge j}$ that sets $d_{j}=1$. Then
    it is easy to see all the $\neg (\bm p_{j}\ne \sigma|_{\bm p_{j}})\land
    d_{j}\implies \satis{\cdot}$ clauses are satisfied, and thus $\alpha\models
    \phi_v$.

    \textit{Inductive step}: $v$ is an $\lor$ node, an $\exists$ node, or a
    non-quantifier-free $\land$ node at level $j$. The \clauseref{Acceptance} clauses force
    $d_{j+1}=1$ whenever $d_j=1$ in these cases. Consider now the
    three cases separately.

    Suppose that $v$ is a $\lor$ node. If $\alpha\models \phi_v$, then there
    exists a child $u$ of $v$ such that $\alpha\models\phi_{u}$. By inductive
    hypothesis we obtain a satisfying assignment $\sigma_{\ge j+1}$ to the
    variables in $B_{\ge j+1}$.
    We now extend $\sigma$ to an assignment of $B_{\ge j}$ by inheriting
    $\sigma_{\ge j+1}$ and setting $q_{j,i}$ as well as all the helper variables
    for level $j$ to $0$, and $d_j=1$. It is not hard to see that this
    extension satisfies all additional clauses.
    For the converse direction, suppose we have a satisfying assignment
    $\sigma_{\ge j}$ to $B_{\ge j}$ with $d_{j}=1$ (and hence also
    $d_{j+1}=1$). Let $u=\node{\sigma_{\ge j}|_{\bm p_{j+1}}}$, then $u$ must be at
    level $j+1$ by the \clauseref{Height} clauses and be a child of $v$ by the
    \clauseref{Traversal} clauses. By inductive hypothesis we obtain a tuple
    $\alpha'\models \phi_{u}$. We claim that this tuple must be the same as the
    tuple $\alpha$ we obtain from $\bm y_{j,\star}$, because of the
    \clauseref{Quantification} and \clauseref{Consistency} clauses. Then this
    implies $\alpha\models\phi_v$.

    Suppose that $v$ is an $\land$ node with a non-quantifier-free child $u$ and
    a quantifier-free child $u'$. The argument is analogous to the $\lor$ case,
    with two differences. For sufficiency, $\alpha\models \phi_v$ implies both
    $\alpha\models \phi_{u}$ and $\alpha\models \phi_{u'}$; when extending
    $\sigma$ from $\sigma_{\ge j+1}$, we
    use~\cref{claim:disjunction-satisfaction} to assign the helper variables
    introduced by $\neg (\bm p_{j}\ne \sigma|_{\bm p_{j}})\land d_j\implies
    \satis{\cdot}$ so that the \clauseref{Literal} clauses for $\phi_{u'}$ are
    satisfied, and set all remaining helper variables for level $j$ to $0$.
    For the converse direction, the \clauseref{Traversal} clauses force
    $\node{\sigma_{\ge j}|_{\bm p_{j+1}}}$ to be specifically $u$, so the same
    argument yields $\alpha\models \phi_{u}$, while the \clauseref{Literal}
    clauses together with~\cref{claim:disjunction-satisfaction} ensure
    $\alpha\models \phi_{u'}$, and hence $\alpha\models \phi_v$.

    Suppose that $v$ is an $\exists x_{\ell}$ node with a child $u$. If
    $\alpha\models \phi_v$, then there exists $\alpha'$ such that
    $\alpha(x_i)=\alpha'(x_i)$ for $i\neq \ell$ and $\alpha'\models \phi_{u}$. By
    inductive hypothesis we obtain an assignment $\sigma_{\ge j+1}$ to $B_{\ge
    j+1}$. We extend $\sigma$ to an assignment of $B_{\ge j}$ by inheriting
    $\sigma_{\ge j+1}$ and setting $q_{j,i}=0$ for $i\neq \ell$,
    $q_{j,\ell}=d_j=1$, and all the helper variables for level $j$ to $0$.
    Since $v$ is a quantification node binding $x_\ell$, the
    \clauseref{Quantification} clauses allow $q_{j,\ell}=1$, making the
    \clauseref{Consistency} clauses for $\bm y_{j,\ell}$ trivially satisfied.
    For the converse direction, suppose we have a satisfying assignment
    $\sigma_{\ge j}$ to $B_{\ge j}$ with $d_j=1$ and hence $d_{j+1}=1$. Then
    $\node{\sigma_{\ge j}|_{\bm p_{j+1}}}$ must be $u$ by the \clauseref{Height}
    and \clauseref{Traversal} clauses. Again, by inductive hypothesis we obtain
    a tuple $\alpha'\models \phi_{u}$. This time we have
    $\alpha(x_i)=\alpha'(x_i)$ for $i\neq \ell$ by the \clauseref{Consistency}
    clauses. However, the assignment of $x_\ell$ makes no difference to whether
    $\alpha\models\phi_v$ as $v$ is an $\exists x_\ell$ node, therefore
    $\alpha\models\phi_v$.
  \end{proof}
  By the inductive argument above applied for $j=1$, consider an assignment
  $\sigma$ to $\bm p_1,\bm y_{1,\star}$. Then in order to have an extension to
  $B_{\ge 1}$ setting $d_1=1$, the \clauseref{Height} clauses force
  $\node{\sigma|_{\bm p_{1}}}$ to be the root, and the \clauseref{Domain}
  clauses force $\tup{\sigma|_{\bm y_{1,\star}}}\ne\emptyset$. Thus
  $\phi_{\node{\sigma|_{\bm p_{1}}}}=\phi$. Also, $\phi$ has no free variables,
  so $\alpha\models \phi$ is equivalent to $G\models \phi$ for any $\alpha$. So
  such an extension exists if and only if $G\models \phi$. Since any assignment
  to $B_{\ge 1}$ can be seen as an extension of some assignment to $\bm p_1,\bm
  y_{1,\star}$, we conclude that $\psi$ is satisfiable if and only if $G\models
  \phi$.
\end{proof}

Then~\cref{thm:fokp-mc-hard-equivalence} is established by
combining~\cref{lem:pw-sattofo} showing
(\ref{pwseth-item2})$\implies$(\ref{pwseth-item1}) and~\cref{lem:pw-to-efokp}
showing (\ref{pwseth-item1})$\implies$(\ref{pwseth-item3}), with the trivial
implication (\ref{pwseth-item3})$\implies$(\ref{pwseth-item2}).

\paragraph{Disclosure of LLM Use.} The results in
\cref{sec:uq-examples,sec:uq-expressibility-limit} were obtained by iterating
with GPT-6 Pro and Gemini Neon. %
Gemini Neon was used to generate the figures. %
GPT-6.2 Sol and Gemini Neon were used to proofread the manuscript and improve
the presentation. %
The remaining work was conducted by the authors, who take full responsibility
for the content of this paper.

\bibliographystyle{plain}
\bibliography{main}

\clearpage
\appendix
\crefalias{section}{appendix}

\section{The expressive power of \uq{}
formulas}\label{sec:uq-examples}

As mentioned in the introduction, $\fo_k\subset \fokt$, and therefore $\fokt$
automatically captures cliques of size $k$, subgraph isomorphism with
fixed patterns of size $k$ and any other properties expressible in $\fo_k$.
Now we give examples of properties that require re-quantification to express.

\paragraph{Distance-$d$ connectivity $\in \fot^3$.}
Fix $d\geq 0$. For distinct variables $u,v,w\in\{x_1,x_2,x_3\}$ and a
quantifier-free step condition $S(u,v)$, let $W_j^{u,v}(w;S)$ express that $w$
can be reached from $u$ in exactly $j$ steps satisfying $S$. Define
\[
  W_0^{u,v}(w;S) := (u=w), \qquad
  W_{j+1}^{u,v}(w;S) := \exists v.\,\bigl(S(u,v)\land W_j^{v,u}(w;S)\bigr).
\]
With $S(u,v)$ defined as $u=v\lor E(u,v)$, $W_d^{x_1,x_3}(x_2;S)$ expresses
that $x_2$ is reachable from $x_1$ in at most $d$ steps.

\paragraph{Odd girth at most $\ell$ $\in \fot^3$.}
For fixed odd $\ell\geq 5$, use the same formula with $S(u,v)=E(u,v)$,
so that every step traverses an edge. On a simple undirected graph the sentence
\[
  \exists x_1\,\exists x_2.\,\bigl(E(x_1,x_2)\land W_{\ell-1}^{x_2,x_3}(x_1;E)\bigr)
\]
asks for a first edge from $x_1$ to $x_2$ followed by exactly $\ell-1$ edges
back to $x_1$. Such an odd closed walk contains an odd cycle of length at
most $\ell$. Conversely, given an odd cycle of length $s\leq\ell$,
traversing one of its edges back and forth $(\ell-s)/2$ additional times
gives a closed walk of length $\ell$.

\paragraph{Fixed-round core peeling $\in \fokt$.}
Fix $k\geq 3$ and $t\geq 1$. In each round of parallel
peeling~\cite{jiang_parallel_2017}, simultaneously delete all vertices of
current degree less than $k-1$ from a simple undirected graph. We ask whether
any vertex survives $t$ rounds. For $k=3$ and $t=2$, this asks whether some
vertex has two distinct neighbors that each have degree at least two in the
original graph.

Define $S_j(z)$ to denote whether $z$ survives $j$ rounds. Set $S_0(z)=\top$ and
let
\[
  S_{j+1}(z) := \exists x_1\cdots\exists x_{k-1}.\,
  \left(\bigwedge_{1\leq a<b\leq k-1} x_a\ne x_b
    \;\land\;
  \bigwedge_{i=1}^{k-1}\bigl(E(z,x_i)\land S_j(x_i)\bigr)\right).
\]
Then $\exists z.\,S_t(z)$ defines the desired query.
In each recursive branch $S_j(x_i)$ only $x_i$ must be preserved. For $j\geq 1$,
reuse the parent's variable $z$ first in every such branch, then use the other
$k-2$ names distinct from $z,x_i$ for the remaining witnesses. Repeating this
choice at each level makes all sibling quantifiers bind the same name and
produces a formula in $\fokt$.

\section{Proof of~\texorpdfstring{\cref{lem:irreducible-nf}}{the linear-time normalization lemma}}\label{sec:linear-reduce}

\irreducibleNf*

\begin{proof}
  Let $n_0=|\psi|$ be the number of nodes in the syntax tree. We perform the
  following operations exhaustively.
  \begin{enumerate}
      \renewcommand{\theenumi}{(R\arabic{enumi})}
      \renewcommand{\labelenumi}{\theenumi}
    \item\label{rule-1} If there exists a consecutive quantifier chain $Q_1
      x_{i_1}Q_2 x_{i_2}\dots Q_{\ell} x_{i_{\ell}}$ for some $\ell$ with
      $i_{1}=i_{a}$ for some $1<a\le \ell$, remove the node $Q_{1} x_{i_1}$.
    \item\label{rule-2} If there exists an $\exists x$ (resp. $\forall x$) node
      whose child is an $\vee$ (resp. $\wedge$) node with children
      $\phi_1,\phi_2$ (which we call a \textit{forbidden pattern}), we replace
      the subtree rooted at that node with a subtree with root $\vee$ and
      children $\exists x.\,\phi_1,\exists x.\,\phi_2$ (resp. root $\wedge$ and
      children $\forall x.\,\phi_1,\forall x.\,\phi_2$).
  \end{enumerate}
  It is easy to see either of the operations above produces the syntax tree for
  an equivalent formula. For simplicity, we create a root node as the parent of
  the original root in the tree.
  For any syntax tree of an $\fo$ formula, quantifier nodes can only have one
  unique child, which means it is safe to say that quantifier nodes will always
  compose a path that connects two non-quantifier nodes. Moreover, quantifier
  nodes cannot be leaves. Therefore, if we contract all the paths of quantifier
  nodes into single edges, the resulting graph is still a tree, denoted by $T$,
  with the same root. It is easy to see that the number of non-quantifier nodes
  remains unchanged throughout the operations, and therefore the tree after
  contraction has at most $n_0+1$ nodes, where each edge corresponds to a path
  of quantifier nodes of size at most $k$. So the size of the final syntax tree
  is at most $(k+1)n_0=O(k|\psi|)$.

  For the running time, we implement an exhaustive application of~\ref{rule-1}
  and~\ref{rule-2} directly on the contracted tree $T$ defined above (which has
    at most $n_0+1$ nodes, each edge storing its sequence of quantifiers from
  uppermost to lowest). Constructing $T$ takes $O(|\psi|)$ time. First, we
  exhaust~\ref{rule-1} on every edge of $T$: scanning each edge's quantifier
  sequence from lowest to uppermost and keeping only the lowest binding of each
  variable name takes time $O(k)$ plus the sequence length, so this pass takes
  $O(k|\psi|)$ time in total and leaves every edge with length at most $k$.

  Next, we traverse the non-quantifier nodes of $T$ in top-down order. When
  visiting a disjunction (resp.\ conjunction) node $v$, let $Q=\exists$ (resp.\
  $Q=\forall$), take the longest suffix of its incoming edge consisting solely
  of $Q$-quantifiers, say $Q x_{i_1} \cdots Q x_{i_m}$, and prepend this suffix
  in the same order to the quantifier sequences of both outgoing edges of $v$.
  Observe that this corresponds to applying~\ref{rule-2} $m$ times from lowest
  ($Q x_{i_m}$) to uppermost ($Q x_{i_1}$). We then exhaust~\ref{rule-1} on each
  of the two outgoing edges by keeping only the lowest binding of each variable
  name. Since every edge has length at most $k$ before prepending, each outgoing
  edge has length at most $2k$ before deduplication and at most $k$ afterwards,
  so processing $v$ takes $O(k)$ time. See the example below for an illustration
  when $v$ is a disjunction node.
  
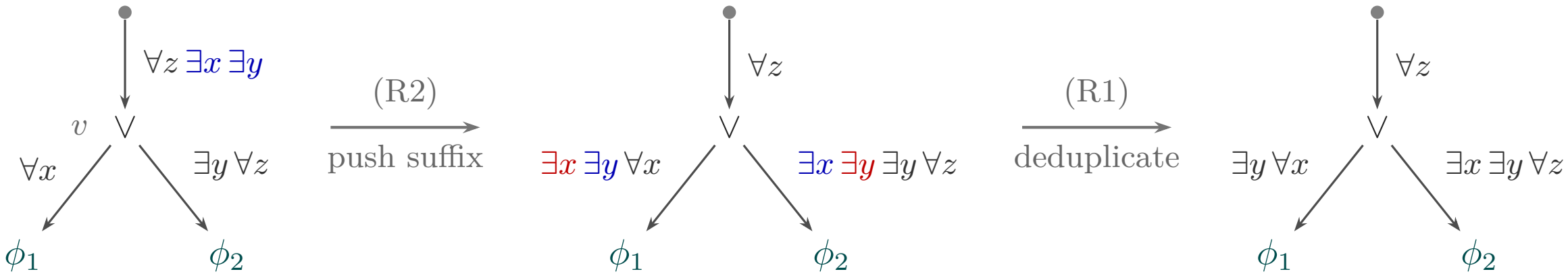
\begin{center}
    \begin{tikzpicture}[
        x=1.22cm, y=1.25cm,
        conn/.style={inner sep=2pt, font=\small, text=black!85},
        sub/.style={inner sep=2pt, font=\small, text=teal!60!black},
        stub/.style={circle, fill=black!50, inner sep=1.3pt},
        qedge/.style={-{Stealth[length=4pt,width=2.8pt]}, semithick, black!70},
        qseq/.style={inner sep=2pt, font=\footnotesize, text=black!80},
        steplbl/.style={inner sep=1.5pt, font=\footnotesize, text=black!60, align=center}
      ]
      \begin{scope}[shift={(0,0)}]
        \node[stub] (p1) at (0, 1.35) {};
        \node[conn] (u1) at (0, 0.45) {$\lor$};
        \node[steplbl, left=3pt of u1] {$v$};
        \node[sub]  (l1) at (-0.82, -0.55) {$\phi_1$};
        \node[sub]  (r1) at ( 0.82, -0.55) {$\phi_2$};

        \draw[qedge] (p1) -- node[qseq, right=3pt] {$\forall z\,{\color{blue!70!black}\exists x\,\exists y}$} (u1);
        \draw[qedge] (u1) -- node[qseq, above left=0pt and 3pt]  {$\forall x$} (l1);
        \draw[qedge] (u1) -- node[qseq, above right=0pt and 3pt] {$\exists y\,\forall z$} (r1);
      \end{scope}

      \draw[-{Stealth[length=4.8pt,width=3.2pt]}, thick, black!55]
      (1.65, 0.45) -- node[steplbl, above=3pt] {\ref{rule-2}} node[steplbl, below=3pt] {push suffix} (2.85, 0.45);

      \begin{scope}[shift={(4.85,0)}]
        \node[stub] (p2) at (0, 1.35) {};
        \node[conn] (u2) at (0, 0.45) {$\lor$};
        \node[sub]  (l2) at (-0.82, -0.55) {$\phi_1$};
        \node[sub]  (r2) at ( 0.82, -0.55) {$\phi_2$};

        \draw[qedge] (p2) -- node[qseq, right=3pt] {$\forall z$} (u2);
        \draw[qedge] (u2) -- node[qseq, above left=0pt and 3pt]  {${\color{red!75!black}\exists x}\,{\color{blue!70!black}\exists y}\,\forall x$} (l2);
        \draw[qedge] (u2) -- node[qseq, above right=0pt and 3pt] {${\color{blue!70!black}\exists x}\,{\color{red!75!black}\exists y}\,\exists y\,\forall z$} (r2);
      \end{scope}

      \draw[-{Stealth[length=4.8pt,width=3.2pt]}, thick, black!55]
      (7.20, 0.45) -- node[steplbl, above=3pt] {\ref{rule-1}} node[steplbl, below=3pt] {deduplicate} (8.40, 0.45);

      \begin{scope}[shift={(10.05,0)}]
        \node[stub] (p3) at (0, 1.35) {};
        \node[conn] (u3) at (0, 0.45) {$\lor$};
        \node[sub]  (l3) at (-0.82, -0.55) {$\phi_1$};
        \node[sub]  (r3) at ( 0.82, -0.55) {$\phi_2$};

        \draw[qedge] (p3) -- node[qseq, right=3pt] {$\forall z$} (u3);
        \draw[qedge] (u3) -- node[qseq, above left=0pt and 3pt]  {$\exists y\,\forall x$} (l3);
        \draw[qedge] (u3) -- node[qseq, above right=0pt and 3pt] {$\exists x\,\exists y\,\forall z$} (r3);
      \end{scope}
    \end{tikzpicture}
  \end{center}

  After $v$ is processed, its incoming edge contains no duplicate variable names
  and no longer ends with a quantifier forming a forbidden pattern with $v$.
  Because the traversal is top-down, no future step will modify $v$ or its
  incoming edge. Thus, when the traversal finishes, neither~\ref{rule-1}
  nor~\ref{rule-2} is applicable anywhere in the formula, so the resulting
  formula is irreducible. Expanding the edges of $T$ back into a syntax tree
  takes $O(k|\psi|)$ time, giving an overall running time of $O(k|\psi|)$.
\end{proof}

\section{Characterization of \texorpdfstring{$\fokt$}{FO\textasciicircum{}k\_UQ}}\label{sec:uq-characterization}

\begin{lemma}\label{lem:uq-characterization}
  A conjunctive (resp.\ disjunctive) subformula is \emph{blocked} if its
  innermost enclosing quantifier is existential (resp.\ universal).
  An $\fok$ formula in NNF is in $\fokt$ if and only if for every blocked
  conjunctive or disjunctive subformula $\phi$, there is a variable that is
  not in the set of free variables of all outermost quantified subformulas in
  $\phi$.
\end{lemma}

\begin{proof}
  For a node $v$, we define $\Phi_v$ to be the set of all outermost quantified
  proper subformulas of $\phi_v$, and define
  \[
    f(v)=\bigcup_{\phi\in \Phi_v}\fv{\phi}.
  \]
  Then the property described in the lemma is equivalent to saying that for
  every blocked connective node $v$, $|f(v)|<k$.
  Suppose the subformula being changed corresponds to node $v$. See the diagram
  below for two illustrations of blocked connective nodes and $f(\cdot)$ with
  $k=3$.
  
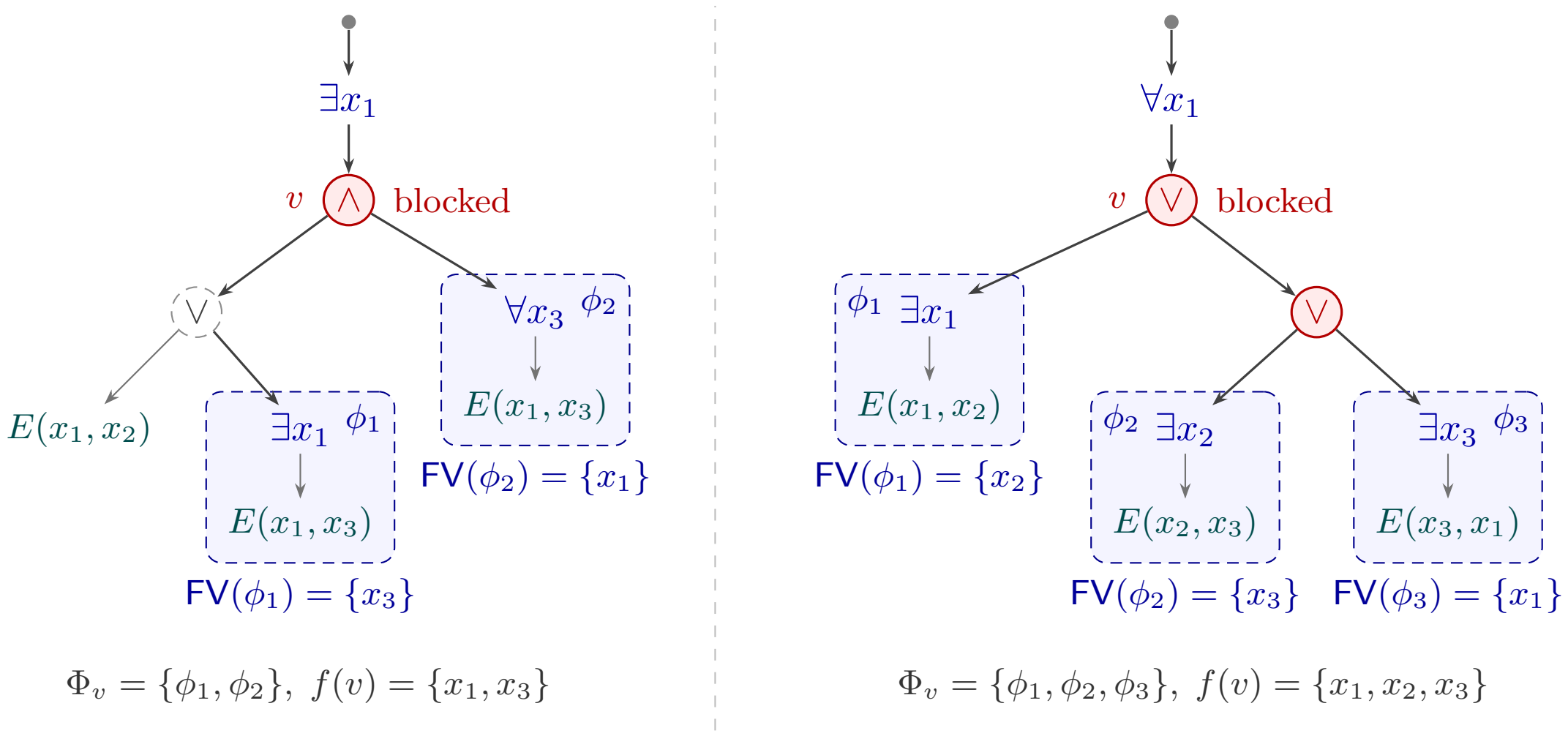
\begin{center}
    \begin{tikzpicture}[
        x=1.25cm, y=1.22cm,
        quant/.style={inner sep=1.8pt, font=\small, text=blue!65!black},
        conn/.style={inner sep=1.8pt, font=\small, text=black!85},
        blocked/.style={circle, draw=red!70!black, fill=red!8, semithick,
        inner sep=1.5pt, font=\small, text=red!70!black},
        unblocked/.style={circle, draw=black!45, densely dashed,
        inner sep=1.5pt, font=\small, text=black!75},
        atom/.style={inner sep=1.8pt, font=\footnotesize, text=teal!60!black},
        stub/.style={circle, fill=black!50, inner sep=1.3pt},
        spine/.style={-{Stealth[length=4pt,width=2.8pt]}, semithick, black!75},
        leaf/.style={-{Stealth[length=4pt,width=2.8pt]}, black!55},
        tag/.style={inner sep=1.5pt, font=\footnotesize},
        subbox/.style={draw=blue!55!black, fill=blue!5, fill opacity=0.80,
        densely dashed, rounded corners=4pt, inner sep=3.5pt}
      ]
      \begin{scope}[shift={(0,0)}]
        \node[stub]      (s1) at (0, 2.20) {};
        \node[quant]     (q1) at (0, 1.62) {$\exists x_1$};
        \node[blocked]   (v)  at (0, 0.88) {$\land$};
        \node[tag, left=3pt of v, text=red!70!black]  {$v$};
        \node[tag, right=3pt of v, text=red!70!black] {blocked};

        \node[unblocked] (w)  at (-1.10, 0.05) {$\lor$};
        \node[atom]      (a0) at (-1.95, -0.82) {$E(x_1,x_2)$};

        \node[quant]     (q2) at (-0.35, -0.82) {$\exists x_1$};
        \node[atom]      (a1) at (-0.35, -1.52) {$E(x_1,x_3)$};

        \node[quant]     (q3) at (1.35, 0.05) {$\forall x_3$};
        \node[atom]      (a2) at (1.35, -0.65) {$E(x_1,x_3)$};

        \draw[spine] (s1) -- (q1);
        \draw[spine] (q1) -- (v);
        \draw[spine] (v)  -- (w);
        \draw[leaf]  (w)  -- (a0);
        \draw[spine] (w)  -- (q2);
        \draw[leaf]  (q2) -- (a1);
        \draw[spine] (v)  -- (q3);
        \draw[leaf]  (q3) -- (a2);

        \begin{pgfonlayer}{background}
          \node[subbox, fit=(q2) (a1)] (b1) {};
          \node[subbox, fit=(q3) (a2)] (b2) {};
        \end{pgfonlayer}
        \node[tag, anchor=north east, text=blue!60!black, xshift=-1.5pt, yshift=-1.5pt]
        at (b1.north east) {$\phi_1$};
        \node[tag, below=2pt of b1, text=blue!60!black] {$\fv{\phi_1}=\{x_3\}$};
        \node[tag, anchor=north east, text=blue!60!black, xshift=-1.5pt, yshift=-1.5pt]
        at (b2.north east) {$\phi_2$};
        \node[tag, below=2pt of b2, text=blue!60!black] {$\fv{\phi_2}=\{x_1\}$};

        \node[tag, align=center, text=black!80] at (-0.25, -2.72) {%
        $\Phi_v = \{\phi_1,\phi_2\},\; f(v) = \{x_1,x_3\}$ };
      \end{scope}

      \draw[dashed, black!25] (2.65, -3.05) -- (2.65, 2.32);

      \begin{scope}[shift={(5.95,0)}]
        \node[stub]    (s2)  at (0, 2.20) {};
        \node[quant]   (rq1) at (0, 1.62) {$\forall x_1$};
        \node[blocked] (vp)  at (0, 0.88) {$\lor$};
        \node[tag, left=3pt of vp, text=red!70!black]  {$v$};
        \node[tag, right=3pt of vp, text=red!70!black] {blocked};

        \node[quant]   (rq2) at (-1.75, 0.05) {$\exists x_1$};
        \node[atom]    (ra1) at (-1.75, -0.65) {$E(x_1,x_2)$};

        \node[blocked] (rc)  at (1.05, 0.05) {$\lor$};
        \node[quant]   (rq3) at (0.10, -0.82) {$\exists x_2$};
        \node[atom]    (ra2) at (0.10, -1.52) {$E(x_2,x_3)$};
        \node[quant]   (rq4) at (2.00, -0.82) {$\exists x_3$};
        \node[atom]    (ra3) at (2.00, -1.52) {$E(x_3,x_1)$};

        \draw[spine] (s2)  -- (rq1);
        \draw[spine] (rq1) -- (vp);
        \draw[spine] (vp)  -- (rq2);
        \draw[leaf]  (rq2) -- (ra1);
        \draw[spine] (vp)  -- (rc);
        \draw[spine] (rc)  -- (rq3);
        \draw[leaf]  (rq3) -- (ra2);
        \draw[spine] (rc)  -- (rq4);
        \draw[leaf]  (rq4) -- (ra3);

        \begin{pgfonlayer}{background}
          \node[subbox, fit=(rq2) (ra1)] (rb1) {};
          \node[subbox, fit=(rq3) (ra2)] (rb2) {};
          \node[subbox, fit=(rq4) (ra3)] (rb3) {};
        \end{pgfonlayer}
        \node[tag, anchor=north west, text=blue!60!black, xshift=1.5pt, yshift=-1.5pt]
        at (rb1.north west) {$\phi_1$};
        \node[tag, below=2pt of rb1, text=blue!60!black] {$\fv{\phi_1}=\{x_2\}$};
        \node[tag, anchor=north west, text=blue!60!black, xshift=1.5pt, yshift=-1.5pt]
        at (rb2.north west) {$\phi_2$};
        \node[tag, below=2pt of rb2, text=blue!60!black] {$\fv{\phi_2}=\{x_3\}$};
        \node[tag, anchor=north east, text=blue!60!black, xshift=-1.5pt, yshift=-1.5pt]
        at (rb3.north east) {$\phi_3$};
        \node[tag, below=2pt of rb3, text=blue!60!black] {$\fv{\phi_3}=\{x_1\}$};

        \node[tag, align=center, text=black!80] at (0.20, -2.72) {%
        $\Phi_{v} = \{\phi_1,\phi_2,\phi_3\},\; f(v) = \{x_1,x_2,x_3\}$ };
      \end{scope}
    \end{tikzpicture}
  \end{center}

  We first show the sufficiency, by proving the property is preserved under the
  operations in~\cref{lem:irreducible-nf}. For~\ref{rule-1}, it is easy to see
  that the set of free variables of $\phi_u$ for every node $u$ which is an
  ancestor of $v$ does not change if we remove the quantifier node labeled
  $Q_1x_{i_1}$, as $x_{i_1}$ is already bound by a later quantifier in the
  chain, so for every connective node $u$ above $v$, $f(u)$ does not change.
  For~\ref{rule-2}, we consider the case where the quantifier node is
  existential, and the other case follows similarly. Before replacing,
  $\fv{\exists x.\,(\phi_1 \vee
  \phi_2)}=\fv{\phi_1}\cup\fv{\phi_2}\setminus\{x\}$, which is equal to
  \[
    \fv{\exists x.\,\phi_1}\cup\fv{\exists
    x.\,\phi_2}=\bigl(\fv{\phi_1}\setminus\{x\}\bigr)\cup\bigl(\fv{\phi_2}\setminus\{x\}\bigr),
  \]
  so all the $f(u)$ for every blocked connective node $u$ above $v$ is not
  affected.
  For the disjunction node $u$ connecting $\phi_1$ and $\phi_2$ itself, before
  replacing it is not blocked, and after replacing we have
  $f(u)=\fv{\phi_1}\cup\fv{\phi_2}\setminus \{x\}$. Then $|f(u)|<k$ holds
  regardless of whether $u$ becomes blocked or not. Therefore, the property is
  preserved by the operations in~\cref{lem:irreducible-nf}. Then for the final
  irreducible formula, for each quantifier node $v$, we take any $x\not\in
  f(v)$, and prepend a vacuous quantifier $\exists x$ to all subformulas in
  $\Phi_v$, and produce a \uq{} formula.

  For the necessity, we consider the contrapositive. Suppose there exists a
  blocked connective node not satisfying the property. Then from the argument
  above, we can never change $f(v)$ for any blocked $v$, and thus in the
  irreducible NNF formula, there exists a connective node $v$ such that $v$ is
  blocked and $|f(v)|=k$. It is easy to see that subformulas in $\Phi_v$ cannot
  start with quantifiers over the same variable, and since every variable is
  free and therefore no vacant variable is available, it cannot be made \uq{} by
  adding vacuous quantifiers.
\end{proof}

\section{The expressive limit of \texorpdfstring{$\fokt$}{FO\textasciicircum{}k\_UQ}}
\label{sec:uq-expressibility-limit}

In this section, we establish the following:
\begin{lemma}\label{lem:uq-expressibility-limit}
  For $k\ge 3$, there exists a property definable in $\fok$ but not in $\fokt$.
\end{lemma}
The witness is a property $J_{k,\bm P}$ asking for a colored copy of a small
base graph $H$ (defined below). We show that it is definable in $\fok$, and then
use a Cai--F\"urer--Immerman-style pair of graphs $A,B$ to show that it is not
definable in $\fokt$.

We consider a fixed vocabulary $\tau=\{E, U_1, U_2\}$, where $E$ is a symmetric,
irreflexive binary relation and $U_1, U_2$ are unary predicates.
Then any $\tau$-structure $G$ can be seen as a simple undirected graph with $4$
colors, where the colors are determined by the following formulas:
\[
  C_{0} = U_1\land U_2,  \quad      C_{1} = U_1\land \neg U_2, \quad
  C_{2} = \neg U_1\land U_2, \quad  C_{3} = \neg U_1\land \neg U_2.
\]

Fix $k\ge 3$ and a partition of $[k]$ into $3$ nonempty sets $\bm
P=\{P_1,P_2,P_3\}$.
We first define a $4$-colored base graph $H$ on $k+3$ vertices
$V(H)=\{v_1,\ldots,v_k,u_1,u_2,u_3\}$ as follows:
\begin{itemize}
  \item the $k$ center vertices $v_1,\ldots,v_k$ have color $C_0$ and form a
    $k$-clique;
  \item the $3$ auxiliary vertices $u_1,u_2,u_3$ have colors $C_1,C_2,C_3$,
    respectively, and form an independent set;
  \item for every $r\in[3]$ and $j\in[k]$, $u_r$ is adjacent to $v_j$ if and
    only if $j\notin P_r$.
\end{itemize}
Observe that each center $v_j$ has degree $k+1$ in $H$, and every pair of
distinct centers shares at least one common auxiliary neighbor (since two
  centers belong to at most two parts of $\bm P$, the auxiliary vertex for the
remaining part is adjacent to both).

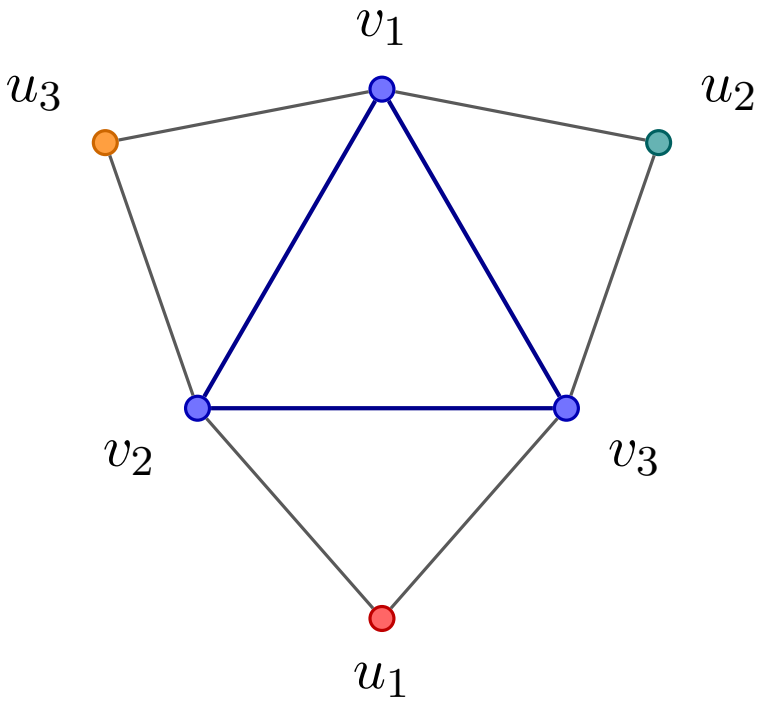
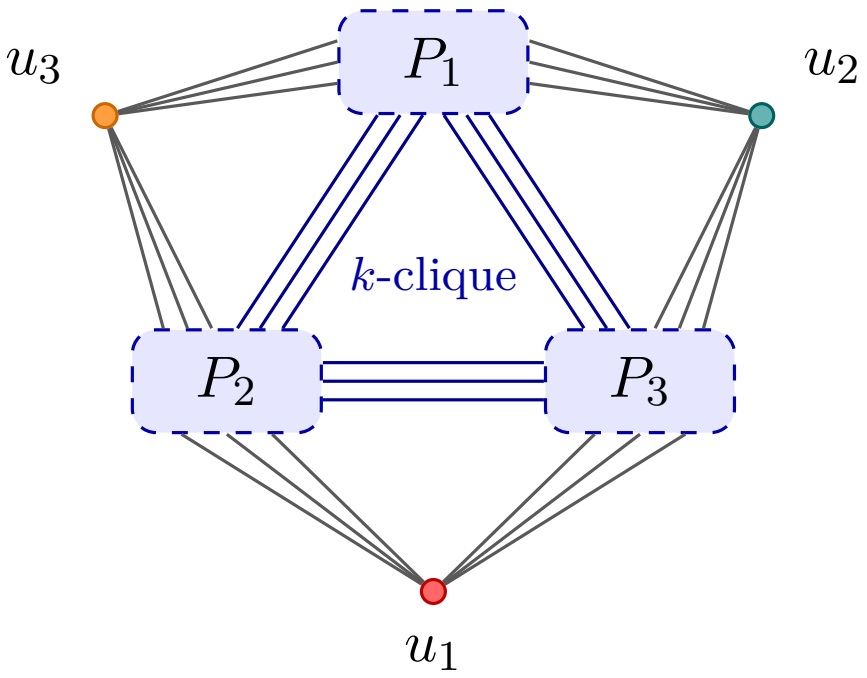
\begin{center}
  \begin{tikzpicture}[
      x=1.22cm, y=1.22cm,
      vdot/.style={circle, semithick, minimum size=4.5pt, inner sep=0pt},
      v0/.style={vdot, draw=blue!70!black, fill=blue!55},
      v1/.style={vdot, draw=red!75!black, fill=red!60},
      v2/.style={vdot, draw=teal!75!black, fill=teal!60},
      v3/.style={vdot, draw=orange!80!black, fill=orange!75},
      grp/.style={rectangle, rounded corners=4.5pt, draw=blue!65!black,
        fill=blue!10, dashed, semithick, minimum width=1.25cm,
      minimum height=0.68cm, inner sep=2.5pt, font=\normalsize},
      cedge/.style={thick, blue!55!black},
      aedge/.style={semithick, black!65},
      every label/.style={font=\normalsize, label distance=2pt}
    ]
    \begin{scope}
      \node[v0, label=above:$v_1$] (v1) at (0, 1.15) {};
      \node[v0, label=210:$v_2$]   (v2) at (-1.0, -0.58) {};
      \node[v0, label=-30:$v_3$]   (v3) at (1.0, -0.58) {};
      \node[v1, label=below:$u_1$] (u1) at (0, -1.72) {};
      \node[v2, label=30:$u_2$]    (u2) at (1.50, 0.86) {};
      \node[v3, label=150:$u_3$]   (u3) at (-1.50, 0.86) {};

      \draw[cedge] (v1) -- (v2) -- (v3) -- (v1);
      \draw[aedge] (u1) -- (v2) (u1) -- (v3);
      \draw[aedge] (u2) -- (v1) (u2) -- (v3);
      \draw[aedge] (u3) -- (v1) (u3) -- (v2);

      \node[font=\small] at (0, -2.52) {$H$ for $k=3$ ($P_r=\{r\}$)};
    \end{scope}

    \begin{scope}[shift={(6.4,0)}]
      \node[grp] (P1) at (0, 1.15) {$P_1$};
      \node[grp] (P2) at (-1.12, -0.58) {$P_2$};
      \node[grp] (P3) at (1.12, -0.58) {$P_3$};
      \node[v1, label=below:$u_1$] (gu1) at (0, -1.72) {};
      \node[v2, label=30:$u_2$]    (gu2) at (1.78, 0.86) {};
      \node[v3, label=150:$u_3$]   (gu3) at (-1.78, 0.86) {};

      \foreach \d in {-3.5pt, 0pt, 3.5pt} {
        \draw[cedge, semithick] ([yshift=\d]P2.east) -- ([yshift=\d]P3.west);
      }
      \foreach \dx in {-0.15cm, 0cm, 0.15cm} {
        \draw[cedge, semithick]
        ([xshift=-0.22cm+\dx]P1.south) -- ([xshift=0.22cm+\dx]P2.north);
        \draw[cedge, semithick]
        ([xshift=0.22cm+\dx]P1.south) -- ([xshift=-0.22cm+\dx]P3.north);
      }
      \node[font=\footnotesize, text=blue!65!black] at (0, -0.02) {$k$-clique};
      \foreach \dx in {-0.30cm, 0cm, 0.30cm} {
        \draw[aedge] (gu1) -- ([xshift=\dx]P2.south);
        \draw[aedge] (gu1) -- ([xshift=\dx]P3.south);
      }
      \foreach \dy in {-4pt, 0pt, 4pt} {
        \draw[aedge] (gu2) -- ([yshift=\dy]P1.east);
        \draw[aedge] (gu3) -- ([yshift=\dy]P1.west);
      }
      \foreach \dx in {0.10cm, 0.26cm, 0.42cm} {
        \draw[aedge] (gu2) -- ([xshift=\dx]P3.north);
        \draw[aedge] (gu3) -- ([xshift=-\dx]P2.north);
      }

      \node[font=\small] at (0, -2.52)
      {General $H$ for $\bm P=\{P_1,P_2,P_3\}$};
    \end{scope}
  \end{tikzpicture}
\end{center}

We define the property $J_{k,\bm P}$ on $\tau$-structures as follows: a graph
$G$ satisfies $J_{k,\bm P}$ if and only if $G$ contains a color-preserving
subgraph (not necessarily induced) isomorphic to $H$ (equivalently, there exist
  a $k$-clique of $C_0$-vertices $v_1,\ldots,v_k$ and vertices $u_1,u_2,u_3$ of
colors $C_1,C_2,C_3$ such that $u_r$ is adjacent to $v_j$ \emph{if} $j\notin P_r$).

We claim that $J_{k,\bm P}$ separates $\fok$ from $\fokt$.
First, $J_{k,\bm P}$ is definable in $\fok$ by the following sentence:
\[
  \exists x_1 \cdots \exists x_k.\,\left(
    \bigwedge_{i=1}^{k} C_0(x_i)
    \,\land\, \bigwedge_{1 \le i < j \le k} \bigl(x_i\neq x_j \land E(x_i, x_j)\bigr)
    \,\land\, \bigwedge_{r=1}^{3} \exists x_{t_r}.\,\left(
      C_r(x_{t_r}) \,\land\, \bigwedge_{j \notin P_r} E(x_{t_r}, x_j)
    \right)
  \right),
\]
where $t_r$ is an arbitrary index in $P_r$.
Indeed, $x_i\neq x_j$ ensures that the $k$ chosen $C_0$-vertices are pairwise
distinct, and the four mutually exclusive colors $C_0,C_1,C_2,C_3$ ensure that
the $3$ chosen auxiliary vertices are distinct from each other and from all
$C_0$-vertices; hence the sentence holds in $G$ if and only if $G$ contains a
color-preserving subgraph isomorphic to $H$.
We also denote this sentence by $J_{k,\bm P}$.

Now we argue that $J_{k,\bm P}$ is not definable in $\fokt$. Namely, we
construct two $4$-colored graphs $A,B$ such that $A\models J_{k,\bm P}$ and
$B\not\models J_{k,\bm P}$, yet no $\fokt$-sentence can distinguish $A$ and
$B$.
For each vertex $w\in V(H)$, let $N_H(w)$ denote the set of neighbors of $w$ in
$H$. Following the Cai--F\"urer--Immerman construction~\cite{cai_optimal_1992},
we define $A$ and $B$ by replacing each vertex $w\in V(H)$ with a \emph{fiber}
defined over subsets of $N_H(w)$:
\begin{itemize}
  \item In $A$, for every $w\in V(H)$, the fiber of $w$ consists of all vertices
    $g_{w,S}$ where $S\subseteq N_H(w)$ has \emph{even} size.
  \item In $B$, the fiber of $v_1$ consists of all vertices $g_{v_1,S}$ where
    $S\subseteq N_H(v_1)$ has \emph{odd} size, while for every $w\neq v_1$ the
    fiber of $w$ is the same as in $A$ (all vertices $g_{w,S}$ for
    $S\subseteq N_H(w)$ of even size).
\end{itemize}
In both $A$ and $B$, every vertex $g_{w,S}$ inherits the color of $w$ in $H$.
Two vertices $g_{w,S}$ and $g_{w',S'}$ are adjacent if and only if
$(w,w')\in E(H)$ and
\begin{equation}
  w'\in S \iff w\in S'.\label{eq:fbr-adjacency}
\end{equation}
In particular, each fiber is an independent set, and there are no edges between
fibers of non-adjacent vertices of $H$.

We first show $J_{k,\bm P}$ distinguishes $A$ and $B$.
It is easy to see $A\models J_{k,\bm P}$ since we can take all the
$g_{w,\emptyset}$ vertices from every fiber to form a color-preserving copy of
$H$. Now we show $B\not\models J_{k,\bm P}$. Suppose for contradiction that $B$
contains a color-preserving copy of $H$, denoted by $H'$. Since each fiber is an
independent set and the colors $C_0,C_1,C_2,C_3$ are mutually exclusive, $H'$
must contain exactly one vertex from each fiber. For each $w\in V(H)$, denote
the unique vertex of $H'$ in the fiber of $w$ by $g_{w,S_w}$ for some
$S_w\subseteq N_H(w)$. Because $|E(H')|=|E(H)|$ and edges in $B$ only connect
fibers of adjacent vertices of $H$, every edge $(w,w')\in E(H)$ must correspond
to an edge $(g_{w,S_w},g_{w',S_{w'}})\in E(H')$. Now consider the parity of
$\sum_{w\in V(H)}|S_w|$. On the one hand,~\cref{eq:fbr-adjacency} implies that
every edge $(w,w')\in E(H)$ contributes either $0$ or $2$ to the sum
$\sum_{w\in V(H)}|S_w|$, depending on whether $w'\in S_w$, and therefore the
sum must be even.
However, in $B$ the fiber of $v_1$ only contains vertices $g_{v_1,S}$ with $|S|$
odd, and the remaining fibers only contain vertices $g_{w,S}$ with $|S|$ even.
Hence the sum must be odd, which is a contradiction.

Now we show that $A$ and $B$ are indistinguishable by $\fokt$.
For each vertex $c\in V(H)$, let $B_c$ be the $4$-colored graph obtained from
$A$ by replacing only the fiber of $c$ with all vertices $g_{c,S}$ where
$S\subseteq N_H(c)$ has \emph{odd} size (and modifying the edges according to
the adjacency rule~\eqref{eq:fbr-adjacency}); thus $B = B_{v_1}$. We call $c$
the \emph{defect} of $B_c$. Two properties are immediate:
\begin{enumerate}
  \item Removing the $c$-fiber from $A$ and $B_c$ yields the exact same graph.
  \item For any edge $(c,d)\in E(H)$, the map $\sigma_{c,d}\colon V(B_c)\to
    V(B_d)$ defined by
    \[
      \sigma_{c,d}(g_{c,S})=g_{c,S\mathbin{\triangle}\{d\}}, \qquad
      \sigma_{c,d}(g_{d,S})=g_{d,S\mathbin{\triangle}\{c\}},
    \]
    and $\sigma_{c,d}(g_{w,S})=g_{w,S}$ for all $w\notin\{c,d\}$ is an
    isomorphism $B_c\cong B_d$ that fixes every vertex outside the $c$- and
    $d$-fibers. Indeed, toggling $d\in S$ on the $c$-fiber flips odd to even,
    and toggling $c\in S$ on the $d$-fiber flips even to odd. Between the $c$-
    and $d$-fibers both sides of~\cref{eq:fbr-adjacency} flip simultaneously,
    while for any $w\notin\{c,d\}$ we have
    $w\in S\mathbin{\triangle}\{d\}\iff w\in S$ (and similarly on the
    $d$-fiber), so all adjacencies involving $w$ are preserved.
    We remark that it is a fiber-preserving isomorphism in the sense that
    $\sigma_{c,d}$ maps vertices of the $w$-fiber in $B_c$ to vertices of the
    $w$-fiber in $B_d$ for every $w\in V(H)$.
\end{enumerate}

By the first property, the defect of $B_c$ is invisible as long as no variable
is assigned to a vertex in the $c$-fiber. By the second property, the defect can
be moved along any edge $(a,b)$ of $H$ by a fiber-preserving isomorphism that
affects only the $a$- and $b$-fibers. Hence, when a quantifier $Qx_i$ places
$x_i$ in the defect fiber $c$, we try to move the defect to a center fiber that
no variable occupies. The only obstacle is when the other $k-1$ variables
already occupy all other $k-1$ center fibers. Here the \uq{} condition is
crucial: all outermost quantifiers below $Qx_i$ bind the same variable $x_j$, so
$x_j$ will be reassigned and the center fiber $d$ it currently occupies will
become free. We therefore move the defect from $c$ to $d$ via an auxiliary
vertex $u$ adjacent to both, whose fiber is always unoccupied. Now we establish
the following lemma.

\begin{lemma}\label{clm:uq-indist}
  Let $Qx_i.\,\varphi$ be a quantified subformula of a \uq{} sentence over
  $\{x_1,\ldots,x_k\}$, let $F=\fv{Qx_i.\,\varphi}$, and let $\alpha\in V(A)^F$.
  If $c$ is a center vertex of $H$ whose fiber is unused by $\alpha$ (so
  $\alpha$ is also a valid assignment in $B_c$), then
  \begin{equation}
    (A,\alpha)\models Qx_i.\,\varphi \iff (B_c,\alpha)\models Qx_i.\,\varphi.
    \label{eq:uq-indist}
  \end{equation}
\end{lemma}

\begin{proof}
  We induct on the size of $Qx_i.\,\varphi$. By the definition of \uq{}, all
  outermost quantified subformulas of $\varphi$ (if any) bind the same variable,
  which we denote by $x_j$. We first observe that for any assignment $\alpha^*
  \in V(A)^{F\cup\{x_i\}}$ and any center $c^*$ whose fiber is unused by
  $\alpha^*$, we have
  \begin{equation}
    (A,\alpha^*)\models\varphi \iff (B_{c^*},\alpha^*)\models\varphi.
    \label{eq:uq-unused-center}
  \end{equation}
  Indeed, all values of $\alpha^*$ lie outside the $c^*$-fiber where $A$ and
  $B_{c^*}$ coincide, so every (unquantified) literal of $\varphi$ agrees in
  $(A,\alpha^*)$ and $(B_{c^*},\alpha^*)$; and every outermost quantified
  subformula also agrees by the induction hypothesis, because the $c^*$-fiber is
  unused by $\alpha^*$.

  Now suppose we have an assignment $\alpha\in V(A)^F$ such that the $c$-fiber
  is unused by $\alpha$. We show that for every $w\in V(H)$, there exists a
  bijection $f_w$ from the $w$-fiber of $A$ to that of $B_c$ such that for every
  vertex $g_{w,S}$ in the $w$-fiber of $A$,
  \begin{equation}
    (A,\alpha\cup\{x_i\mapsto g_{w,S}\})\models\varphi
    \iff (B_c,\alpha\cup\{x_i\mapsto f_w(g_{w,S})\})\models\varphi.
    \label{eq:uq-fiber-bij}
  \end{equation}
  Taking these bijections over all $w\in V(H)$ yields a bijection between $V(A)$
  and $V(B_c)$ preserving the truth value of $\varphi$, which
  proves~\cref{eq:uq-indist}. We construct $f_w$ in three cases.

  \emph{Case 1: $w\neq c$}. Define $f_w(g_{w,S})=g_{w,S}$. Since the $c$-fiber
  is unused by $\alpha'=\alpha\cup\{x_i\mapsto g_{w,S}\}$,
  applying~\cref{eq:uq-unused-center} with $c^*=c,\alpha^*=\alpha'$ directly
  gives~\cref{eq:uq-fiber-bij}.

  \emph{Case 2: $w=c$ and some other center $c'\neq c$ has its fiber unused by
  $\alpha$}. Since the $c'$-fiber is unused by
  $\alpha'=\alpha\cup\{x_i\mapsto g_{c,S}\}$,
  applying~\cref{eq:uq-unused-center} with $c^*=c',\alpha^*=\alpha'$ gives
  $(A,\alpha')\models\varphi \iff (B_{c'},\alpha')\models\varphi$.
  Then define $f_c(g_{c,S})=g_{c,S\mathbin{\triangle}\{c'\}}$. The isomorphism
  $\sigma_{c,c'}\colon V(B_c)\to V(B_{c'})$ fixes $\alpha$ and sends
  $f_c(g_{c,S})=g_{c,S\mathbin{\triangle}\{c'\}}$ to $g_{c,S}$, so isomorphism
  invariance gives
  \[
    (B_c,\alpha\cup\{x_i\mapsto f_c(g_{c,S})\})\models\varphi
    \iff (B_{c'},\alpha')\models\varphi \iff (A,\alpha')\models\varphi.
  \]

  \emph{Case 3: $w=c$ and the remaining $k-1$ center fibers are all occupied by
  $\alpha$}.
  Then $F=X_{\overline i}$ has size $k-1$ and its variables occupy the $k-1$
  center fibers other than $c$; in particular, the fibers of $u_1,u_2,u_3$
  are unused by $\alpha$.
  We choose an auxiliary neighbor $u\in\{u_1,u_2,u_3\}$ of $c$ as follows.
  If $\varphi$ has an outermost quantified subformula and $j\neq i$, we know
  $\alpha(x_j)=g_{d,S_d}$ for some center $d\neq c$, and then we let $u$ be a
  common auxiliary neighbor of $c$ and $d$.
  Otherwise, we let $u$ be any auxiliary neighbor of $c$.
  Define $f_c(g_{c,S})=g_{c,S\mathbin{\triangle}\{u\}}$. Write
  $\alpha'_A=\alpha\cup\{x_i\mapsto g_{c,S}\}$ and
  $\alpha'_B=\alpha\cup\{x_i\mapsto f_c(g_{c,S})\}$, and we now argue that
  \begin{equation}
    (A,\alpha'_A)\models\varphi \iff (B_c,\alpha'_B)\models\varphi.\label{eq:uq-fiber-bij-2}
  \end{equation}
  It suffices to show that every literal and every outermost quantified
  subformula has the same truth value on both sides.
  \begin{description}
    \item[Literals.]
      Every vertex in $\alpha(F)$ lies in some center fiber $v_t$ $(v_t\not=c)$,
      and since $v_t\in S\mathbin{\triangle}\{u\}\iff v_t\in S$ (as $v_t\neq
      u$), the vertices $g_{c,S}$ and $f_c(g_{c,S})$ have the same color and the
      same adjacencies to $\alpha(F)$. Moreover, $A$ and $B_c$ coincide on
      $\alpha(F)$, since $\alpha(F)$ avoids the $c$-fiber. Therefore, all
      literals agree.
    \item[Outermost quantified subformulas, case $j=i$.]
      Such a subformula $Q'x_i.\,\psi$ does not have $x_i$ free, so the
      restrictions of $\alpha'_A$ and $\alpha'_B$ to $\fv{Q'x_i.\,\psi}$ are
      equal in which the $c$-fiber is unused. Then the induction hypothesis
      applied to $Q'x_i.\,\psi$ shows that it agrees in $A$ and $B_c$.
    \item[Outermost quantified subformulas, case $j\neq i$.]
      For any outermost quantified subformula $Q'x_j.\,\psi$, let $\alpha''_A,
      \alpha''_B$ be the restrictions of $\alpha'_A,\alpha'_B$ to
      $\fv{Q'x_j.\,\psi}$ (most importantly, $\{x_j\mapsto g_{d,S_{d}}\}$ is
      removed). Then the composed isomorphism
      $\sigma_{u,d}\circ\sigma_{c,u}\colon V(B_c)\to V(B_d)$ sends
      $\alpha''_B(x_i)=f_c(g_{c,S})$ to $\alpha''_A(x_i)=g_{c,S}$ by definition,
      and for every $t\not=i$ fixes $\alpha''_A(x_t),\alpha''_B(x_t)$ since they
      lie outside the $c$-, $u$-, and $d$-fibers. This means
      $\sigma_{u,d}\circ\sigma_{c,u}\circ\alpha''_B=\alpha''_A$.
      Then by isomorphism invariance, $(B_c,\alpha''_B)\models Q'x_j.\,\psi \iff
      (B_d,\alpha''_A)\models Q'x_j.\,\psi$. Moreover, the $d$-fiber becomes
      unused in $\alpha''_A$, and the induction hypothesis applied to
      $Q'x_j.\,\psi$ and $B_d$ gives $(B_d,\alpha''_A)\models Q'x_j.\,\psi \iff
      (A,\alpha''_A)\models Q'x_j.\,\psi$. Together, these give
      $(B_c,\alpha''_B)\models Q'x_j.\,\psi \iff (A,\alpha''_A)\models
      Q'x_j.\,\psi$.
  \end{description}
  Since all literals and all outermost quantified subformulas agree,
  \cref{eq:uq-fiber-bij-2} follows.
\end{proof}

For the empty assignment $\alpha=\emptyset$, the center $v_1$ is unused.
Applying~\cref{clm:uq-indist} with $c=v_1$ (where $B_{v_1}=B$) to a \uq{}
sentence $\varphi$ shows that it has the same truth value in $A$ and $B$, and
therefore $A\models\varphi\iff B\models\varphi$. Thus $J_{k,\bm P}$ is not
definable in $\fokt$, which completes the proof
of~\cref{lem:uq-expressibility-limit}.

\end{document}